\documentclass[twocolumn,amsmath,amssymb,floatfix,prl,footinbib,superscriptaddress]{revtex4-1}

\usepackage{amsmath,amssymb,natbib,bm,graphicx,url,epsf,color}
\usepackage[english]{babel}
\usepackage{wasysym}
\usepackage{MnSymbol}
\usepackage{amsmath}
\usepackage{graphicx}
\usepackage{subcaption}
\usepackage{pdfpages}
\usepackage[colorinlistoftodos]{todonotes}
\usepackage[colorlinks=true, allcolors=blue]{hyperref}
\usepackage[labelfont=bf,justification=raggedright,labelsep = space]{caption}
\usepackage{ragged2e}

\newcommand{\LL}{LL}
\newcommand{\QH}{QH}
\newcommand{\IQH}{IQH}
\newcommand{\FQH}{FQH}
\newcommand{\RIQHE}{RIQHE}
\newcommand{\BLG}{BLG}
\newcommand{\hBN}{h-BN}

\newcommand{\Vtg}{V_{\mathrm{tg}}}
\newcommand{\Vbg}{V_{\mathrm{bg}}}

\newcommand{\Rxx}{R_\mathrm{xx}}
\newcommand{\sigmaxx}{\sigma_\mathrm{xx}}
\newcommand{\sigmaxy}{\sigma_\mathrm{xy}}

\newcommand{\nel}{n_{\mathrm{e}}}
\newcommand{\Tapex}{T_0}

\makeatletter
\AtBeginDocument{\let\LS@rot\@undefined}
\makeatother

\makeatletter
\def\NAT@spacechar{}
\makeatother

\begin{document}

\title{Valley-balanced reentrant integer quantum Hall effect in bilayer graphene}

\author{G. Aissani}
\affiliation{Laboratoire de Physique de l’Ecole normale sup\'erieure, ENS, Universit\'e PSL,
CNRS, Sorbonne Universit\'e, Universit\'e Paris Cit\'e, F-75005 Paris, France
}

\author{E. Anderson}
\affiliation{Universit\'e Paris-Saclay, CNRS, Centre de Nanosciences et de Nanotechnologies (C2N), 91120 Palaiseau, France
}

\author{A. Zhang}
\affiliation{Laboratoire de Physique de l’Ecole normale sup\'erieure, ENS, Universit\'e PSL,
CNRS, Sorbonne Universit\'e, Universit\'e Paris Cit\'e, F-75005 Paris, France
}

\author{K. Watanabe}
\affiliation{Research Center for Electronic and Optical Materials, National Institute for Materials Science, 1-1 Namiki, Tsukuba 305-0044, Japan} 

\author{T. Taniguchi} 
\affiliation{Research Center for Materials Nanoarchitectonics, National Institute for Materials Science,  1-1 Namiki, Tsukuba 305-0044, Japan}

\author{J.-M. Berroir}
\affiliation{Laboratoire de Physique de l’Ecole normale sup\'erieure, ENS, Universit\'e PSL,
CNRS, Sorbonne Universit\'e, Universit\'e Paris Cit\'e, F-75005 Paris, France
}
\author{E. Baudin}
\affiliation{Laboratoire de Physique de l’Ecole normale sup\'erieure, ENS, Universit\'e PSL,
CNRS, Sorbonne Universit\'e, Universit\'e Paris Cit\'e, F-75005 Paris, France
}
\author{G. F\`eve}
\affiliation{Laboratoire de Physique de l’Ecole normale sup\'erieure, ENS, Universit\'e PSL,
CNRS, Sorbonne Universit\'e, Universit\'e Paris Cit\'e, F-75005 Paris, France
}
\author{G. C. M\'enard}
\affiliation{Laboratoire de Physique de l’Ecole normale sup\'erieure, ENS, Universit\'e PSL,
CNRS, Sorbonne Universit\'e, Universit\'e Paris Cit\'e, F-75005 Paris, France
}

\author{C. Liu}
\affiliation{Université Paris-Saclay, CNRS, Laboratoire de Physique des Solides, 91405 Orsay, France
}

\author{R. Ribeiro-Palau}
\affiliation{Universit\'e Paris-Saclay, CNRS, Centre de Nanosciences et de Nanotechnologies (C2N), 91120 Palaiseau, France
}

\author{F.D. Parmentier}
\affiliation{Laboratoire de Physique de l’Ecole normale sup\'erieure, ENS, Universit\'e PSL, CNRS, Sorbonne Universit\'e, Universit\'e Paris Cit\'e, F-75005 Paris, France }

\date{\today}

\begin{abstract}

Electron solids in partially filled Landau levels compete with fractional quantum Hall liquids, and internal degrees of freedom such as layer or valley can change how they form. In Bernal bilayer graphene, the valley index of electrons in the zero-energy Landau level largely determines the layer they occupy, so that a displacement field continuously tunes the valley balance. Here we report a reentrant integer quantum Hall state in ultra-clean bilayer graphene, where the $\nu=-2$ plateau reappears inside a partially filled sub-Landau level, consistent with an electron solid. This state forms only near the crossing of two specific sub-Landau levels of opposite valleys. It survives within a displacement field window several times smaller than the field driving the nearby orbital transitions, yet an order of magnitude wider than the valley transition of the surrounding liquid. Its boundary in filling factor, displacement field and temperature follows an elliptic form. This form is captured by a phenomenological Ginzburg–Landau model in which charge order competes with valley polarization, and which predicts a reduced valley polarizability of the solid. As the magnetic field increases, the state shifts toward half filling of the sub-Landau level while its onset temperature barely changes. Our results establish valley balance as an \textit{in situ} control parameter for the competition between electron solids and fractional quantum Hall liquids.

\end{abstract}

\maketitle
















\section{Introduction}

\begin{figure*}[ht]
\centering
\includegraphics[width=0.98\textwidth]{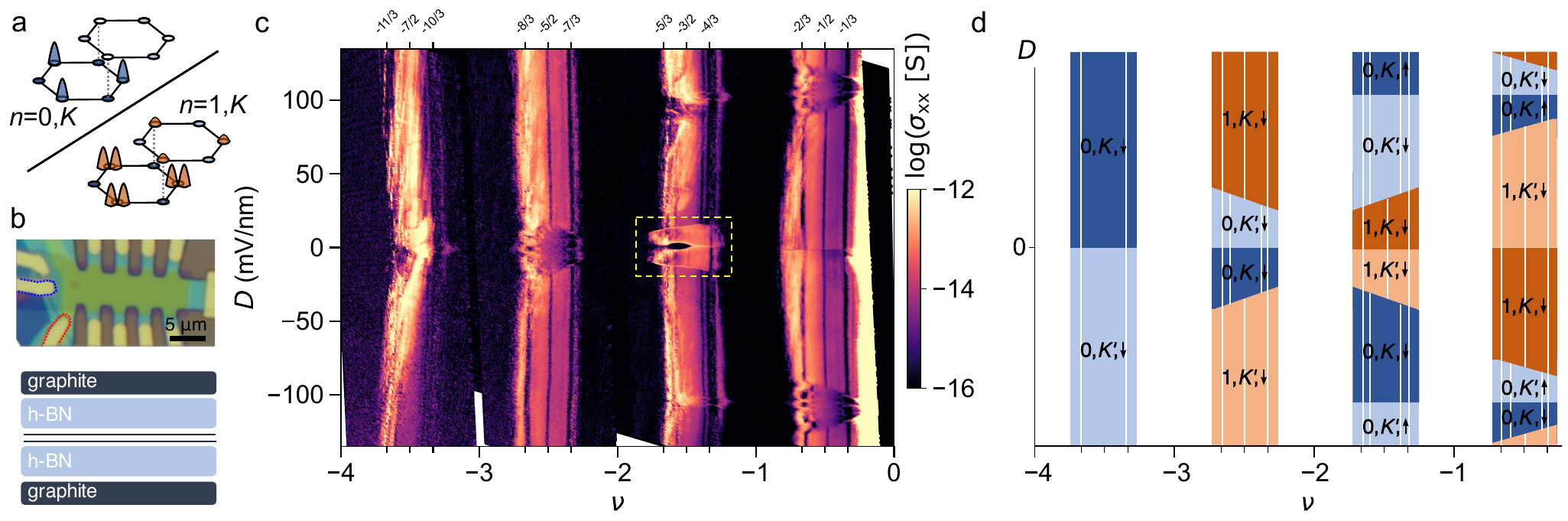}
\caption{\label{fig1} \textbf{$\vert$ Even and odd-denominator states in bilayer graphene. a,} Sketch of the real space wavefunction distribution on the \BLG~lattice for the ($n=0,K$) (top) and ($n=1,K$) (bottom) sub-\LL s. \textbf{b,} Optical micrograph of the sample (top). Blue (resp. red) dashed line: lead of the back (resp. top) gate. Bottom: schematic of the van-der-Waals heterostructure. \textbf{c,} Longitudinal conductivity $\sigmaxx$ (in log scale) versus filling factor $\nu$ and displacement field $D$, measured at $B=12~$T and $T=10~$mK. The yellow dashed square highlights the region studied in this work. \textbf{d,} Schematics of the orbital, valley, and spin polarization of the sub-Landau levels corresponding to the data in \textbf{c}. The color and saturation respectively encode the orbital number (blue: $n=0$, orange: $n=1$), and valley index (deep: $K$, pale: $K'$).}  
\end{figure*}

In low-dimensional electronic systems, the competition between Coulomb interactions and kinetic energy can lead to the formation of electron solids~\cite{Wigner1934}. In particular, in the quantum Hall (\QH) regime, Landau quantization quenches the kinetic energy, and interactions can form spatially modulated charge-ordered phases. First observed in GaAs/AlGaAs two-dimensional electron gases~\cite{Andrei1988,Willett1988}, such solids take several forms: Wigner crystals (with one electron per site), bubble phases (with several), and stripe phases~\cite{Koulakov1996,Moessner1996}. Because a solid pinned by disorder does not conduct, isotropic crystals and bubbles produce insulating phases or, when the lower Landau levels (LLs) are filled, a reentrant integer quantum Hall effect (\RIQHE), where the Hall resistance returns to the neighboring integer plateau inside a partially filled level~\cite{Cooper1999,Eisenstein2002}. Stripes yield strongly anisotropic transport~\cite{Lilly1999,Du1999}. Transport thus signals an electron solid, but not necessarily its internal structure. Signatures of electron solids have recently been reported in ultra-clean graphene~\cite{Chen2019,Yang2023,Seiler2025,Haug2026}, and Wigner crystals have been directly imaged by scanning tunneling microscopy in bilayer~\cite{Tsui2024} and rhombohedral multilayer~\cite{Sun2026} graphene. 

Additional electronic degrees of freedom, such as spin, layer, or valley, can change how electrons crystallize. Bilayer systems, where electrons can occupy either of two layers, are the simplest example. The competition between intra- and inter-layer Coulomb interactions as well as interlayer tunneling determines the formation of either a single crystal shared by both layers, or of two interlocking crystals, one in each layer~\cite{Narasimhan1995,Zheng1995}. Such a bilayer solid was proposed to explain an insulating state observed in wide GaAs quantum wells hosting two coupled electron layers~\cite{Manoharan1996}, and correlated bilayer Wigner crystals have been reported at zero magnetic field in two MoSe$_2$ monolayers separated by hexagonal boron nitride~\cite{Zhou2021}.

Bernal bilayer graphene (\BLG) adds a new ingredient to this problem. In its zero-energy \LL, electrons carry a valley index ($K$ or $K'$) which largely determines the layer they occupy~\cite{McCann2006}. A perpendicular displacement field therefore continuously transfers electrons from one valley, and one layer, to the other. Because the layer separation is much smaller than the magnetic length, the intra- and interlayer Coulomb repulsions are nearly equal on the scale of the magnetic length. Thus, whether valley balance can stabilize an electron solid, and in what form, is an open question. By analogy with double-layer systems, the solid could consist of two interpenetrating crystals, one per valley, or of a single crystal whose electrons are coherently shared between the valleys~\cite{Narasimhan1995,Zheng1995}. Hartree-Fock calculations for \BLG~also predict crystals with a spatial valley texture~\cite{Cote2010,Sakurai2012}. Alternatively, a single-valley solid could form near balance simply because the competing fractional quantum Hall liquids are weaker~\cite{Huang2022}. Electron crystals have recently been reported in \BLG~at crossings between sub-\LL s with different orbital character but equal valley, and attributed to orbital mixing~\cite{Haug2026}; at crossings between valleys, such a phase has so far only been hinted at~\cite{Kumar2025}.

Here we report a \RIQHE~in ultra-clean \BLG, at the crossing between two sub-Landau levels (sub-\LL s) of the zero-energy \LL~with identical spin and orbital characters but opposite valleys. This state, consistent with an electron solid, survives only within a narrow window of displacement field around valley balance, several times smaller than the field driving the nearby orbital transitions, yet an order of magnitude wider than the valley transition of the surrounding liquid. Mapping it as a function of filling factor, displacement field, temperature, and magnetic field, we find a closed phase boundary at high magnetic fields that shifts toward half filling as the field increases. We describe the phase boundary with a phenomenological Ginzburg–Landau model in which charge order competes with valley polarization. Beyond the shape of the boundary, the model predicts that the solid should resist valley polarization, a property that layer-sensitive capacitance measurements can test directly and that would help discriminate between the scenarios outlined above.

\subsection{Zero-energy Landau level of bilayer graphene}

The band structure of Bernal \BLG~gives rise to a zero-energy Landau level where, in addition to the spin and valley degrees of freedom, the $n=0$ and $n=1$ orbital parts of the wavefunction are degenerate~\cite{McCann2006}. This 8-fold degeneracy is lifted at high magnetic field by a combination of single particle (\textit{e.g.} Zeeman) and many-body (exchange) effects, leading to 8 distinct sub-\LL s with full spin $(\uparrow,\downarrow)$, valley $(K,K')$ and orbital $(n=0,n=1)$ polarization~\cite{Barlas2008,Zhao2010}. The filling sequence of the 8 sub-\LL s is controlled by the carrier density $\nel$ through the filling factor $\nu=\nel h/eB$ ($h$ is Planck's constant, $e$ the electron charge, and $B$ the magnetic field perpendicular to the \BLG~plane) and the electric displacement field $D$. Because the Zeeman (spin), displacement-field (valley/layer) and orbital splittings are similar in size and depend differently on $B$ and $D$, the sub-levels cross and reorder, and exchange interactions select the filling order.

An important feature of the zero-energy \LL~ is the fact that the valley degree of freedom and the layer polarization are strongly linked~\cite{McCann2006}, illustrated in Fig.~\ref{fig1}a for valley $K$. The $n=0,K$ wavefunction is located solely on the $A_1$ sublattice, thus fully confining it to the bottom layer. The $n=1,K$ wavefunction is predominantly located on the $A_1$ sublattice, with a small component on the $A_2$ sublattice, thus again leading to a strong (but not full) localization on the bottom layer. 

For valley $K'$, the situation is reversed, and the wavefunction is predominantly located in the top layer. Thus, the displacement field $D$ directly acts on the valley degree of freedom by changing the layer balance, such that tuning $\nu$ and $D$ allows exploring the phase diagram of the 8 crossing sub-\LL s of the zero-energy \LL~\cite{Feldman2009,Weitz2010,Zhao2010,Hunt2017,Zibrov2017,Li2017}, driving transitions between various spin, valley, and orbital number polarizations.


\section{Sample and transport measurements}

Fig.~\ref{fig1}b shows an optical micrograph of the sample as well as a schematic depiction of the heterostructure. The \BLG~flake is encapsulated between two \hBN~crystals (top: $16~$nm, bottom: $26~$nm), and two thin graphite crystals are used as top and bottom gate, allowing tuning the carrier density and displacement field. The density of the ungated graphene regions near the Ti/Au edge contacts~\cite{Wang2013} is tuned using the $\mathrm{SiO}_2$(285~nm)$/$Si substrate, with gate voltages $\vert V_\mathrm{Si}\vert \approx 30-70~$V applied onto the Si. The longitudinal conductivity $\sigmaxx$ measured at $B=12~$T and $T=10~$mK is plotted in Fig.~\ref{fig1}c as a function of the filling factor and displacement field, for negative $\nu$ (see Appendix C for data at $\nu>0$). Pronounced $\sigmaxx$ minima appear around integer values of $\nu$, corresponding to plateaus of the integer quantum Hall (\IQH)~effect. The transitions between integer plateaus show additional minima at fractional values of $\nu$, particularly at third (\textit{e.g.} $\nu=-2/3$) and half (\textit{e.g.} $\nu=-5/2$) fillings, that correspond to fractional quantum Hall (\FQH)~states.

\begin{figure}[ht]
\centering
\includegraphics[width=0.48\textwidth]{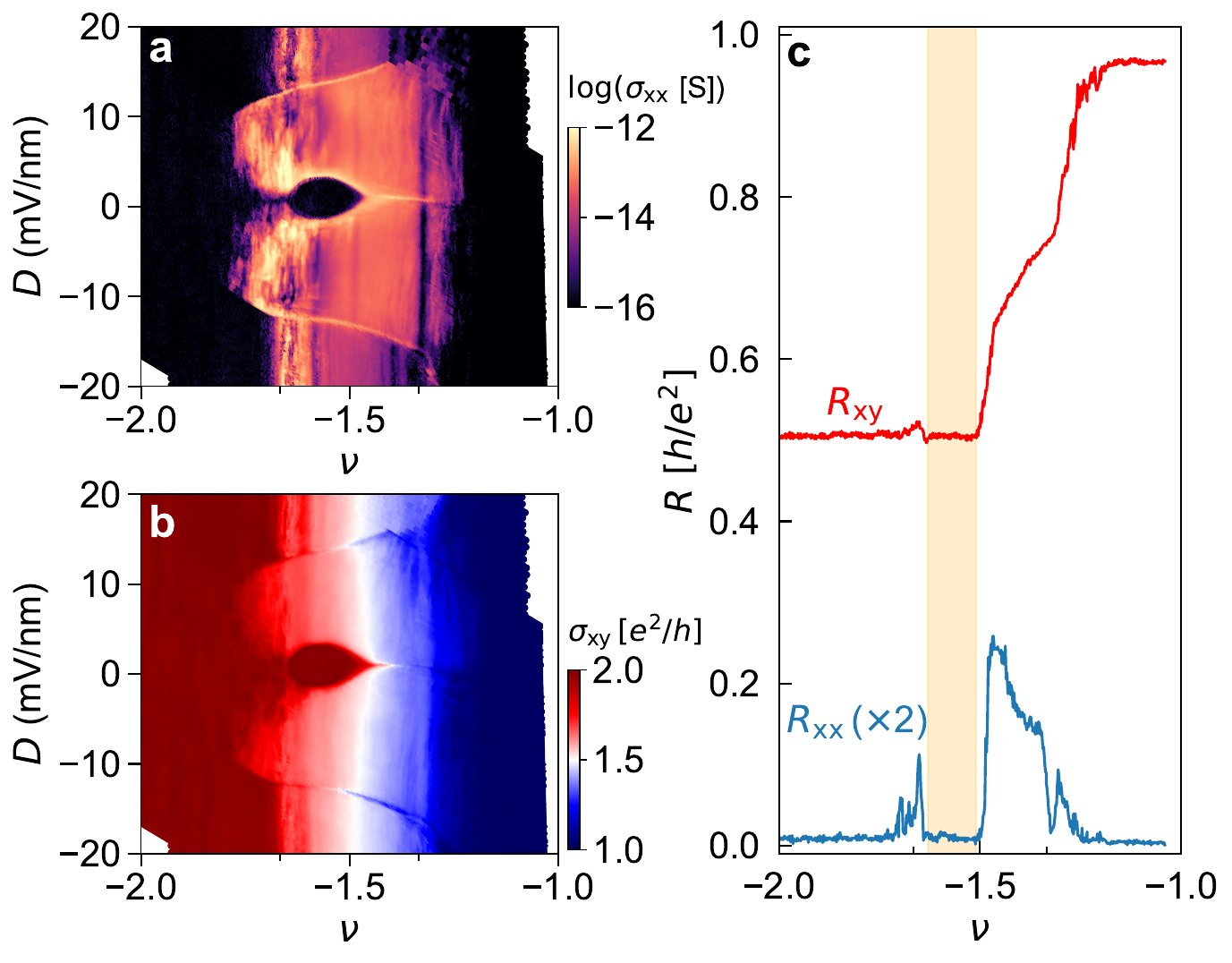}
\caption{\label{fig2} \textbf{$\vert$ Reentrant integer quantum Hall effect at a valley transition. a,} Zoom on the region highlighted by the yellow dashed square in the $\sigmaxx$ measurement at $B=12~$T and $T=10~$mK of Fig.~\ref{fig1}c. \textbf{b,} Transverse conductivity $\sigmaxy$, measured simultaneously. \textbf{c,} Linecuts at $D=0$ of the corresponding longitudinal (blue) and transverse (red) resistances.
}
\end{figure}

\begin{figure*}[ht]
\centering
\includegraphics[width=0.98\textwidth]{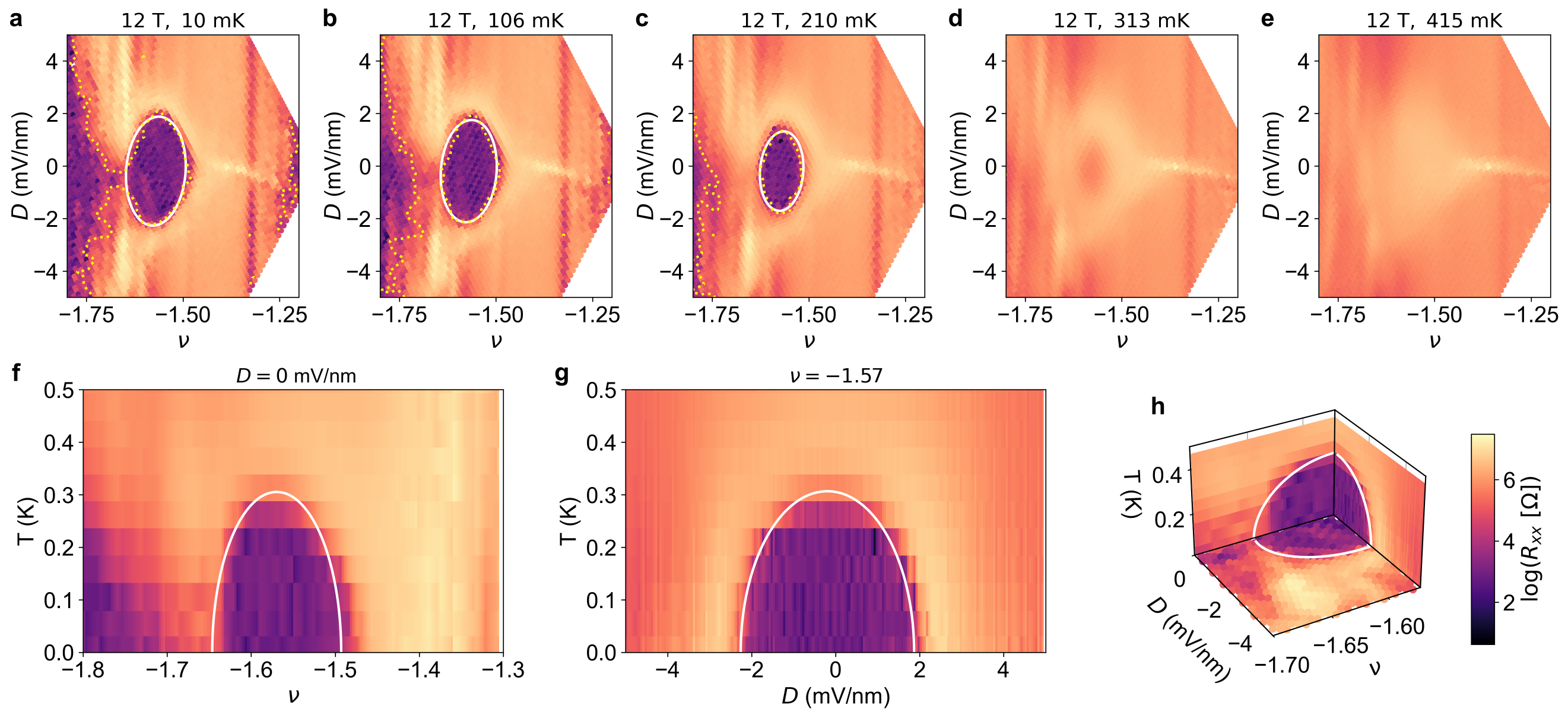}
\caption{\label{fig3:Tdep} \textbf{$\vert$ Temperature dependence and Ginzburg-Landau analysis. a-e,} $\log(R_\mathrm{xx})$ measured at $B=12~$T versus $\nu$ and $D$, at $T=10~$mK (\textbf{a}), $106~$mK (\textbf{b}), $210~$mK (\textbf{c}), $313~$mK (\textbf{d}) and $415~$mK (\textbf{e}). The white ellipses in \textbf{a} and \textbf{c} correspond to the joint Ginzburg-Landau (G-L) fits of the $\Rxx=100~\Omega$ contour (yellow dotted line) at 10~mK and 210~mK; the white ellipse in \textbf{b} is the G-L prediction at 106~mK using the parameters extracted from the fits in \textbf{a} and \textbf{c}.  \textbf{f,} $\log(R_\mathrm{xx})$ versus $\nu$ and $T$, at $D=0~$mV$/$nm. \textbf{g,} $\log(R_\mathrm{xx})$ versus $D$ and $T$, at $\nu=-1.57$. \textbf{h,} $\log(R_\mathrm{xx})$ versus $\nu$, $D$, and $T$. The white lines in \textbf{f},\textbf{g}, and \textbf{h} are G-L predictions using the parameters extracted from the corresponding ellipses shown in \textbf{a} and \textbf{c}. The color scale is the same for all panels, indicated in the bottom right.
%
}
\end{figure*}

Fig.~\ref{fig1}d shows a diagram of the transitions corresponding to the data of Fig.~\ref{fig1}c, in agreement with the current understanding of the spin, valley, and orbital symmetry breakings of the zero-energy \LL~of \BLG~\cite{Hunt2017,Zibrov2017,Li2017,Huang2022,Huang2025,Kumar2025,Haug2026}. In particular, the $n=0$ sub-\LL s with $K$ and $K'$ valley polarizations (resp. deep blue and pale blue in Fig.~\ref{fig1}d) do not host even-denominator \FQH~states, in contrast with the $n=1$ sub-\LL s (deep orange: $K$, pale orange: $K'$). Our measurements show several characteristic features of \FQH~physics in the zero energy \LL~of ultra-clean \BLG, such as the sharp transitions between $n=1$-polarized sub-\LL s, the cascade of transitions between fractional states of $n=0$-polarized sub-\LL s~\cite{Huang2022}, or the finite slope of the transitions between $n=0$ and $n=1$-polarized sub-\LL s~\cite{Hunt2017}. These occur at values of displacement field in good agreement with previous results obtained at similar magnetic field~\cite{Kumar2025}. In addition, shallow $\sigmaxx$ minima can be observed at $\nu=-3+7/13$ and $\nu=-1+7/13$ (see Appendix C, Fig.~\ref{fig:daughterstates}), that correspond to the predicted daughter states of a Pfaffian state at half filling, also recently observed in \BLG~\cite{Huang2022,Kumar2025}. In the following, we focus on the region delimited by the yellow dashed square in Fig.~\ref{fig1}c, in the vicinity of the transition between the $\vert n=1,K,\downarrow\rangle$ and $\vert n=1,K',\downarrow\rangle$ sub-\LL s.

\begin{figure*}[ht]
\centering
\includegraphics[width=0.99\textwidth]{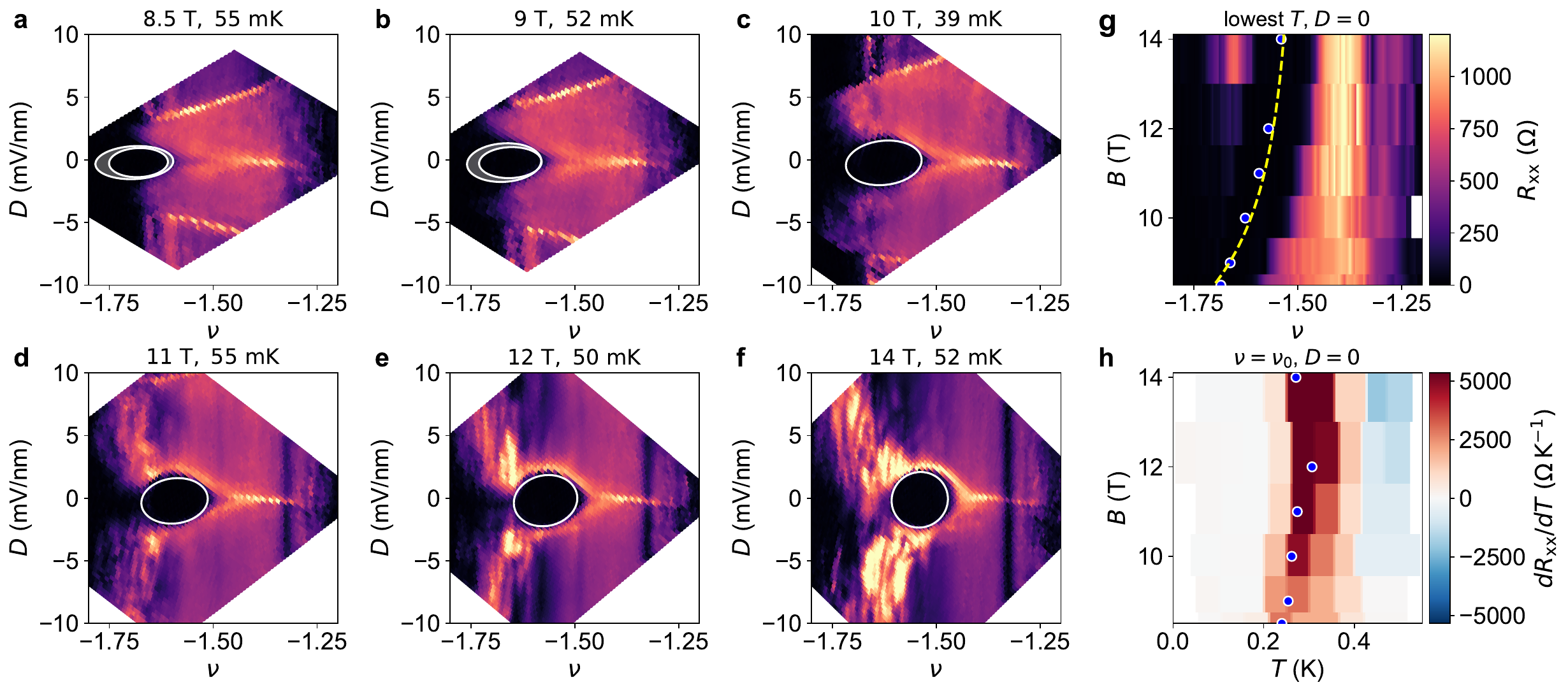}
\caption{\label{fig4:Bdep} \textbf{$\vert$ Magnetic field dependence. a-f,} $R_\mathrm{xx}$ versus $\nu$ and $D$, for magnetic fields ranging from $B=8.5~$T (\textbf{a}) to $B=14~$T (\textbf{f}), around $T=50~$mK. White ellipses in \textbf{a} and \textbf{b}: manual G-L adjustments of the $\Rxx=100~\Omega$ boundary at 8.5 and 9~T. White ellipses in \textbf{c-f}: G-L fits of the $\Rxx=100~\Omega$ boundary for each magnetic field. \textbf{g,} $R_\mathrm{xx}$ versus $\nu$ and $B$, compiled from the linecuts at $D=0~$mV$/$nm of the data shown in \textbf{a-f}. Blue symbols: centers of the G-L ellipses $\nu_0$. The yellow dashed line is a phenomenological guide for the eye following the ellipse centers (see text). The color scale is the same for panels \textbf{a-g}, indicated on the right of panel \textbf{g}. \textbf{h,} $d\Rxx/dT$ at $\nu=\nu_0$ and $D=0$ versus $T$ and $B$. Blue symbols are the $\Tapex$ values extracted from the ellipses shown in \textbf{a-f}.
}
\end{figure*}

\section{Reentrant \IQH~state}

Fig.~\ref{fig2}a shows a high resolution zoom on this region. Its main feature is the droplet-shaped pocket of zero $\sigmaxx$, centered around $D=0$, that interrupts the $\sigmaxx$ minima at $\nu=-2+1/3$, $\nu=-2+2/5$, and $\nu=-2+1/2$. This zero extends up to relatively small displacement field $\vert D\vert\leq2.5~$mV$/$nm, significantly smaller than the field at which the $n=1\rightarrow n=0$ transition occurs ($\vert D\vert\approx10-15~$mV$/$nm), but an order of magnitude larger than the $K\leftrightarrow K'$ transition line which can be observed at $\nu>-3/2$ and $D\approx0$. Fig.~\ref{fig2}b shows that it is accompanied by a transverse conductivity quantized to $\sigmaxy=2e^2/h$, that is, a reentrance of the $\nu=-2$ plateau deep inside the partially filled sub-\LL. This is further confirmed by linecuts of $R_\mathrm{xx}$ and $R_\mathrm{xy}$ at $D=0$ plotted in Fig.~\ref{fig2}c, showing a departure from the $\nu=-2$ plateau at $\nu\approx-1.7$ followed by a reentrance of this plateau between $\nu\approx-1.6$ and $\nu\approx-1.5$ (note that the $R_\mathrm{xy}$ plateau at $\nu=-1$ is not exactly quantized to $h/e^2$ because of the heavy filtering present in our measurement system which induces capacitive losses for high sample resistance even at frequencies below $10~$Hz). This behavior is that of the \RIQHE, and suggests the formation of an electron solid, stabilized by strong electronic interactions, which competes with \FQH~states~\cite{Eisenstein2002,Xia2004,Monarkha2012}. An important difference with previous observations of \RIQHE~states, including in graphene~\cite{Chen2019,Yang2023,Domaretskiy2026}, is the asymmetry of our observation with respect to half-filling, where no $\nu=-1$ reentrant state is observed for $\nu>-1.5$. 

We tested several wiring configurations where the current was fed along different directions of the sample, all displaying the \RIQHE~pocket, making a macroscopically aligned stripe phase less likely. No other clear signature of \RIQHE~was observed in our sample, including in $K\leftrightarrow K'$ transitions in the electron side ($\nu>0$) of the $(\nu,D)$ diagram (see Appendix C Fig.~\ref{fig:electronside}). Note that hints of the observed reentrant state can be seen in ref.~\cite{Kumar2025} (see in particular Supplementary Figs. 7 and 21 of ref.~\cite{Kumar2025}).

\section{Temperature dependence and Ginzburg-Landau analysis}

The temperature dependence of the reentrant state was investigated by repeating the $(\nu,D)$ maps at various temperatures ranging from $10~$mK to at least $500~$mK. Figs.~\ref{fig3:Tdep}a-e show the evolution at $B=12~$T, up to $415~$mK. As the temperature increases, the reentrant state shrinks both in $\nu$ and $D$. At $T=210~$mK a sizable region of zero $R_\mathrm{xx}$ is still observed. At $313~$mK, the $\Rxx=0$ region turns into a shallow minimum, which becomes a soft maximum at $415~$mK. The latter can be qualitatively understood by the fact that the local maximum circling the reentrant state at low temperature broadens and merges into a soft maximum at high $T$. The high-$\Rxx$ line along $D\approx0$ at $\nu>-3/2$, corresponding to the $K\leftrightarrow K'$ valley transition, is not broadened as strongly by the increase of the temperature, nor does it appear to enter into the \RIQHE~pocket as $T$ is raised. As we discuss in the following, this suggests a different degree of valley polarization inside and outside the pocket. 

The boundary of the pocket, which we fix at $\Rxx=100~\Omega$, can be fitted in the $(\nu,D)$ plane using the Ginzburg-Landau (G-L) model introduced below and derived in Appendix D. We consider the possibility that a pinned charge modulation underlies the reentrant state and that valley polarization raises the energy cost of this modulation. 
In this picture, the charge order localizes the carriers of the partially filled sub-\LL, restoring conductance quantization according to the number of fully filled \LL s. A polarization toward either valley raises the energy cost of forming this modulation. The reentrant state is therefore most robust where the $K$ and $K'$ sub-\LL s are degenerate and is progressively destabilized as the displacement field polarizes the system, which naturally yields a pocket closed in $D$ (and, through the filling and temperature dependence of the modulation cost, in $\nu$ and $T$). At a fixed magnetic field, the boundary is parametrized by:
\begin{align}
 \Tapex^2-T^2=C_\nu\Delta \nu^2+C_D\Delta D^2+2C_{\nu D}  \Delta \nu\Delta  D,
 \label{eq:GLellipse}
\end{align}
where $\Tapex$ is the maximum temperature of the boundary, $\Delta \nu=\nu-\nu_0$, and $\Delta D=D-D_0$ ($\nu_0$ and $D_0$ define the center of the reentrant state in filling factor and displacement field, respectively). The term $C_{\nu D}$ allows for a slight tilt of the reentrant state in the $(\nu, D)$ plane. 

We compare this model with our data as follows. The white ellipses in Fig.~\ref{fig3:Tdep}a and c are joint fits of the $\Rxx=100~\Omega$ boundary with Eq.~\eqref{eq:GLellipse} at 10~mK and 210~mK, using a single set of parameters, which fixes in particular $\Tapex=306$~mK at $B=12$~T. These parameters then predict the boundary at all other temperatures, as shown by the ellipse at 106~mK (Fig.~\ref{fig3:Tdep}b) and by the half ellipses in the $(\nu,T)$ and $(D,T)$ planes at $D=0$ and $\nu=-1.57$ (Fig.~\ref{fig3:Tdep}f and g). The model accurately captures the full three-dimensional boundary (Fig.~\ref{fig3:Tdep}h), down to $T/\Tapex\approx0.03$. In particular, it accounts for the saturation of the pocket size at low temperature, a behavior previously observed in GaAs~\cite{Deng2012} and graphene~\cite{Chen2019}, but fitted with phenomenological parabolas. The filling factor and layer imbalance evolution of an electron solid boundary was also measured in wide GaAs quantum wells~\cite{Manoharan1996}, where it did not follow an ellipse.


Note that the physical hypothesis of the G-L model is that an imbalance between the two valleys raises the energy cost of the charge modulation. This implies different valley polarizabilities between the electron liquid and electron solid phases, with the latter being less polarizable (see calculations in Appendix D). This prediction could be directly probed with layer polarizability measurements~\cite{Hunt2017,Zibrov2017}.

\section{Magnetic field dependence}

Repeating the measurements of Fig.~\ref{fig3:Tdep} at different magnetic fields allows us to track the full evolution of the reentrant state between $B=8.5~$T and our maximum attainable field of $B=14~$T. Fig.~\ref{fig4:Bdep}a-f shows $(\nu,D)$ maps of $R_\mathrm{xx}$ around $50~$mK for six different magnetic fields, displaying a remarkable behavior of the reentrant state: as the field is increased, the reentrant state gradually shifts from the end of the $\nu=-2$ plateau towards half filling (note also that Fig.~\ref{fig4:Bdep}a-f show the appearance and strengthening of the $R_\mathrm{xx}$ minima at $\nu=-2+2/3$ and $\nu=-2+1/2$, although the latter seems to be more pronounced at $B=12~$T than at $B=14~$T). For $B\geq 10~$T, the \RIQHE~pocket can be fitted by the G-L ellipse of Eq.~\ref{eq:GLellipse} (white lines), with the procedure described in the previous section. Below 10~T, the \RIQHE~pocket significantly merges with the $\nu=-2$ plateau, preventing a full G-L fit; nonetheless, manual elliptic G-L adjustments (white lines in Fig.~\ref{fig4:Bdep}a-b) reproduce well the partial boundary of the \RIQHE~pocket. In this case, the G-L parameters are less constrained (particularly $\nu_0$ and $C_\nu$), reflected by the two distinct ellipses and the white shaded regions in both plots.

The magnetic field evolution of the reentrant state's size and position is shown in Fig.~\ref{fig4:Bdep}g. Plotting the $(\nu,B)$ dependence of $R_\mathrm{xx}$ at $D=0$ showcases the gradual shift in $\nu$ of the reentrant state as $B$ increases, with an apparent saturation of its position at large $B$ toward half-filling. This is confirmed by the evolution of the center of the fitted ellipses $\nu_0$
, shown as blue-filled circles, which follows the \textit{ad hoc} functional $B(\nu)=A\times|\nu+3/2|^{-0.28}$ (with $A\approx5.43$), shown as the yellow dashed line. The temperature dependence at various magnetic field reveals that the onset temperature weakly increases with magnetic field. This is shown in Fig.~\ref{fig4:Bdep}h, which plots $d\Rxx/dT$ versus $T$ and $B$, displaying a small shift of the $\Rxx(T)$ inflection point with $B$, especially at low $B$. This is confirmed by plotting the extracted G-L ellipse temperature apex $T_0$, which follows the $d\Rxx/dT$ maximum. 

\begin{figure}[h!]
\centering
\includegraphics[width=0.48\textwidth]{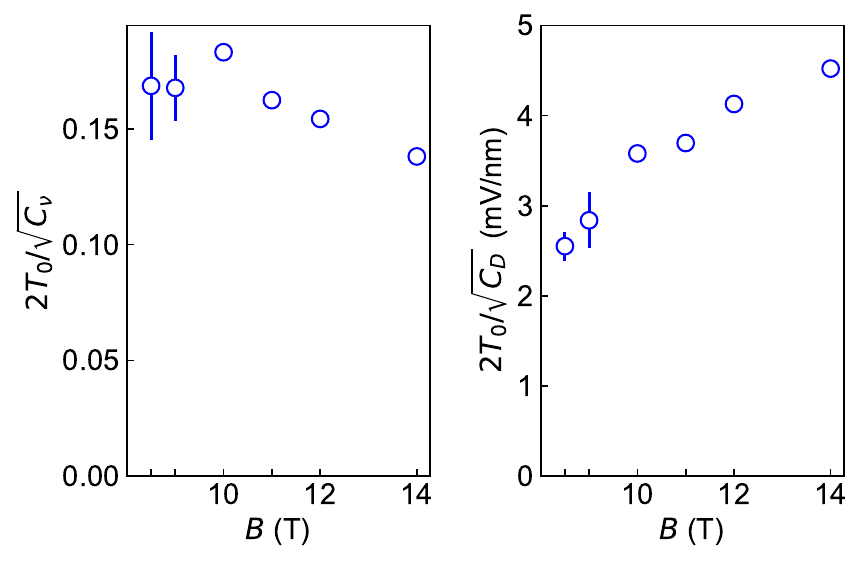}
\caption{\label{fig5-nuDspanvsB} \textbf{$\vert$ Filling factor and displacement field extension.} Extracted $2T_0/\sqrt{C_\nu}$ (left) and $2T_0/\sqrt{C_D}$ (right), respectively corresponding to the filling factor and displacement field extension of the \RIQHE~state at $T=0$, versus $B$. The error bars for $B\leq9~$T correspond to the two different adjustments shown in Fig.~\ref{fig4:Bdep}.
}
\end{figure}

Fig.~\ref{fig4:Bdep}a-f also show that the $(\nu,D)$ aspect ratio of the \RIQHE~pocket changes with magnetic field. The displacement field extension slightly increases, albeit on a much smaller scale than the $n=1\rightarrow n=0$ transition that occurs at markedly larger $\vert D \vert$ as $B$ increases. Contrarily, the filling factor extension slightly decreases; this behavior is shown in the $B$ evolution of $2T_0/\sqrt{C_\nu}$ and $2T_0/\sqrt{C_D}$ plotted in Fig.~\ref{fig5-nuDspanvsB}, respectively corresponding to zero-temperature $\nu$ and $D$ widths of the \RIQHE~pocket. Note that due to the partial merging of the pocket with the $\nu=-2$ plateau at $B<10~$T, there is a larger uncertainty on the $\nu$ width.

\section{Discussion}

Our observation of a reentrant $\nu=-2$ state that vanishes at small $|D|$ is consistent with an electron solid that is most stable near valley balance and destabilized as the valleys become polarized. Among the scenarios outlined in the introduction, a single-valley solid favored by weaker competing liquids would likely produce a line of finite $\Rxx$ inside the pocket, separating two \RIQHE~regions of opposite valley polarization. We observe no such line at any temperature, whereas the $K\leftrightarrow K'$ transition line of the surrounding liquid is clearly resolved and ends at the pocket boundary. This suggests that an abrupt valley switch within the solid is unlikely. However, transport alone cannot distinguish between the remaining candidates: two interpenetrating valley-polarized crystals, a valley-coherent crystal, or a valley-textured one.

The magnetic field dependence provides further constraints. As $B$ increases, the pocket narrows in $\nu$ and widens in $D$, while its onset temperature increases only weakly, more slowly than the $\sqrt{B}$ or $B$ scaling expected for the Coulomb energy of quantum Hall solids~\cite{Deng2012,Chen2019}. The $D$ extent of the pocket gives an independent energy scale: destroying the solid requires a valley splitting of $\sim1~\mathrm{K}>\Tapex\approx0.3~$K, estimated from the zero-field interlayer potential~\cite{Huang2022} and reduced for the $n=1$ orbital by its partial layer polarization~\cite{Hunt2017}. The fact that this scale grows with $B$ while $\Tapex$ barely changes suggests that $\Tapex$ reflects the melting or depinning of the solid rather than its energy gain over the liquid. The narrowing in $\nu$ is consistent with Hartree-Fock calculations for a single-valley $n=1$ level in \BLG, where fractional liquids become favorable over a growing range of filling as $B$ increases~\cite{Dora2023}. Finally, the absence of a reentrant partner at $\nu>-3/2$, in contrast with the pairs symmetric about half filling commonly observed in GaAs, may reflect the particle–hole symmetry breaking caused by strong Landau-level mixing in \BLG~\cite{Haug2026}.

The 3-dimensional half-ellipse of the G-L model describes the full $(\nu,D,T)$ boundary (Eq.~\ref{eq:GLellipse}). Near $\Tapex$ it reduces to the parabolic shape used previously~\cite{Deng2012,Chen2019}, while at low temperature it captures the saturation of the pocket size, as expected for a phase boundary, whose position must become independent of temperature as $T\to0$. The small tilt in $(\nu,D)$ indicates that electrons added away from $\nu_0$ mainly enter one valley, slightly shifting the balance point. The central assumption of the model (valley polarization raises the cost of charge order) implies a reduced valley polarizability of the solid (Eq.~\ref{eq:GL-polarizability}).

Several probes could identify the structure of the solid. Layer-resolved capacitance~\cite{Hunt2017,Zibrov2017} would test the predicted reduced polarizability and distinguish a gradual polarization change across the pocket from an abrupt switch. Microwave spectroscopy, which has resolved distinct solid phases in wide GaAs quantum wells~\cite{Hatke2014}, would probe the pinning modes of the solid~\cite{Lewis2005,Wang2015}. Scanning tunneling microscopy, which has imaged Wigner crystals in \BLG~\cite{Tsui2024} and is predominantly sensitive to the top layer, could in principle distinguish two interpenetrating valley crystals from a single valley-coherent crystal. Measurements at higher field, around 25~T where even-denominator gaps are maximal~\cite{Li2017}, would test whether the pocket settles at half filling.

In summary, a reentrant integer quantum Hall state consistent with an electron solid forms in \BLG~only within a narrow window around valley balance, which the displacement field tunes in situ. Valley balance thus emerges as a control parameter for the competition between electron solids and fractional quantum Hall liquids, making \BLG~a platform to study how internal degrees of freedom shape electron crystallization.

\section{Acknowledgments}

 This work was funded by the ANR (ANR-24-CE47-2695 NONABEG), was supported by the European Union's Horizon Europe research and innovation programme under the Marie Skłodowska-Curie Postdoctoral Fellowship (TOPOMAX, Grant Agreement No. 101207481), and was done within the C2N micro nanotechnologies platforms, partly supported by the RENATECH network and the General Council of Essonne. K.W. and T.T. acknowledge support from the JSPS KAKENHI (Grant Numbers 21H05233 and 23H02052), the CREST (JPMJCR24A5), JST and World Premier International Research Center Initiative (WPI), MEXT, Japan. The authors warmly thank Brian Skinner and Jun Zhu for enlightening discussions. C.L. also thanks Corentin Morice and Andrej Mesaros for helpful discussions on the theoretical interpretation of the experimental results.

\section{APPENDIX A: DEVICE FABRICATION AND CHARACTERIZATION}

The van der Waals heterostructure device in this study was fabricated using standard 2D materials fabrication techniques. The constituent graphite and \hBN~layers were mechanically exfoliated onto Si/SiO2 substrates and identified using an optical microscope, with flake cleanliness and thicknesses confirmed using atomic force microscopy (AFM). The bottom gate graphite flake was shaped using anodic oxidation lithography, and the complete van der Waals stack (\hBN/graphite/\hBN/bilayer graphene/\hBN/graphite) was assembled using standard polycarbonate-based dry transfer techniques. Elevated temperatures during the stacking and meltdown process were used to enhance the ‘bubble squeezing’ or self-cleaning effect of 2D materials, ensuring a clean and bubble-free interface between layers. The top graphite gate edge was shaped to match the bottom gate via electron beam lithography and CHF3/O2 reactive ion etching through the capping \hBN, top gate graphite, and part of the top gate \hBN. Metallic contacts to the bilayer graphene, top gate, and bottom gate graphite were created using electron beam lithography, reactive ion etching to expose the material edge, and electron beam metal deposition of 10nm/100nm Ti/Au. The final device geometry, including definition of the dual gated bilayer graphene edges, was then established using electron beam lithography and reactive ion etching. The device consists in two identical parts connected by a low-transparency contact (see full optical micrograph in Fig.~\ref{fig:Rxxtopandbottom}). The measurements shown in the main text are obtained in the top part (shown in Fig.~\ref{fig1} b). 

\begin{figure}[h!]
\centering
\includegraphics[width=0.48\textwidth]{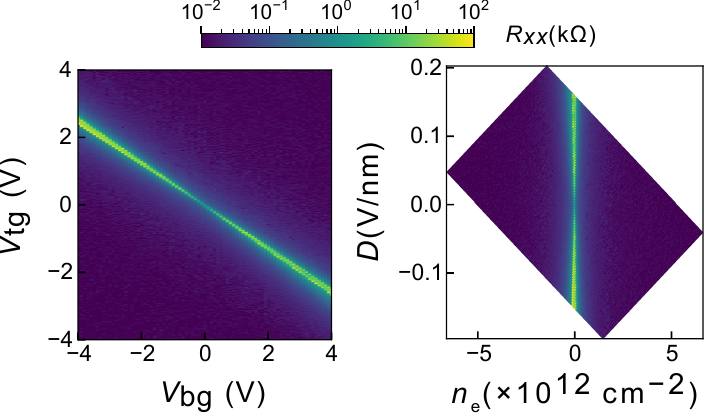}
\caption{\label{fig:Rxx-B=0} \textbf{$\vert$ Zero-field characterization.} Left: $\Rxx$ versus $\Vbg$ and $\Vtg$ at $B=0~$T and $T=1.2~$K. Right: same data as left panel, plotted as a function of $\nel$ and $D$.
}
\end{figure}

Fig.~\ref{fig:Rxx-B=0} shows the measurement of $\Rxx$ at zero magnetic field versus the top and back gates (left panel), displaying the usual resistance increase at the charge neutrality point along a diagonal line with negative slope in the $(\Vbg,\Vtg)$ plane. Using the encapsulating top and bottom \hBN~thicknesses $d_\mathrm{tg/bg}$ and the dielectric constant of \hBN~$\epsilon\approx3.4$ allows converting $(\Vbg,\Vtg)$ into $(\nel,D)$: $\nel=[C_\mathrm{tg}(\Vtg-\Vtg^0)+C_\mathrm{bg}(\Vbg-\Vbg^0)]/e$ and $D=[C_\mathrm{tg}(\Vtg-\Vtg^0)-C_\mathrm{bg}(\Vbg-\Vbg^0)]/2\epsilon_0$, where $C_\mathrm{tg/bg}=\epsilon_0\epsilon/d_\mathrm{tg/bg}$ is the capacitance per unit area between gate and BLG, and $(\Vtg^0,\Vbg^0)$ are the gate voltages of zero density and zero displacement field. $D$ is expressed in units of electric field $D/\epsilon_0$ (mV$/$nm). The result of this conversion for the $B=0$ data is shown in the right panel of Fig.~\ref{fig:Rxx-B=0}, with the $\Rxx$ maximum, centered at $\nel=0$, increasing for finite $D$ as a gap opens at the charge neutrality point.

 \section{APPENDIX B: LOW-TEMPERATURE MEASUREMENTS}

\begin{figure}[ht]
\centering
\includegraphics[width=0.48\textwidth]{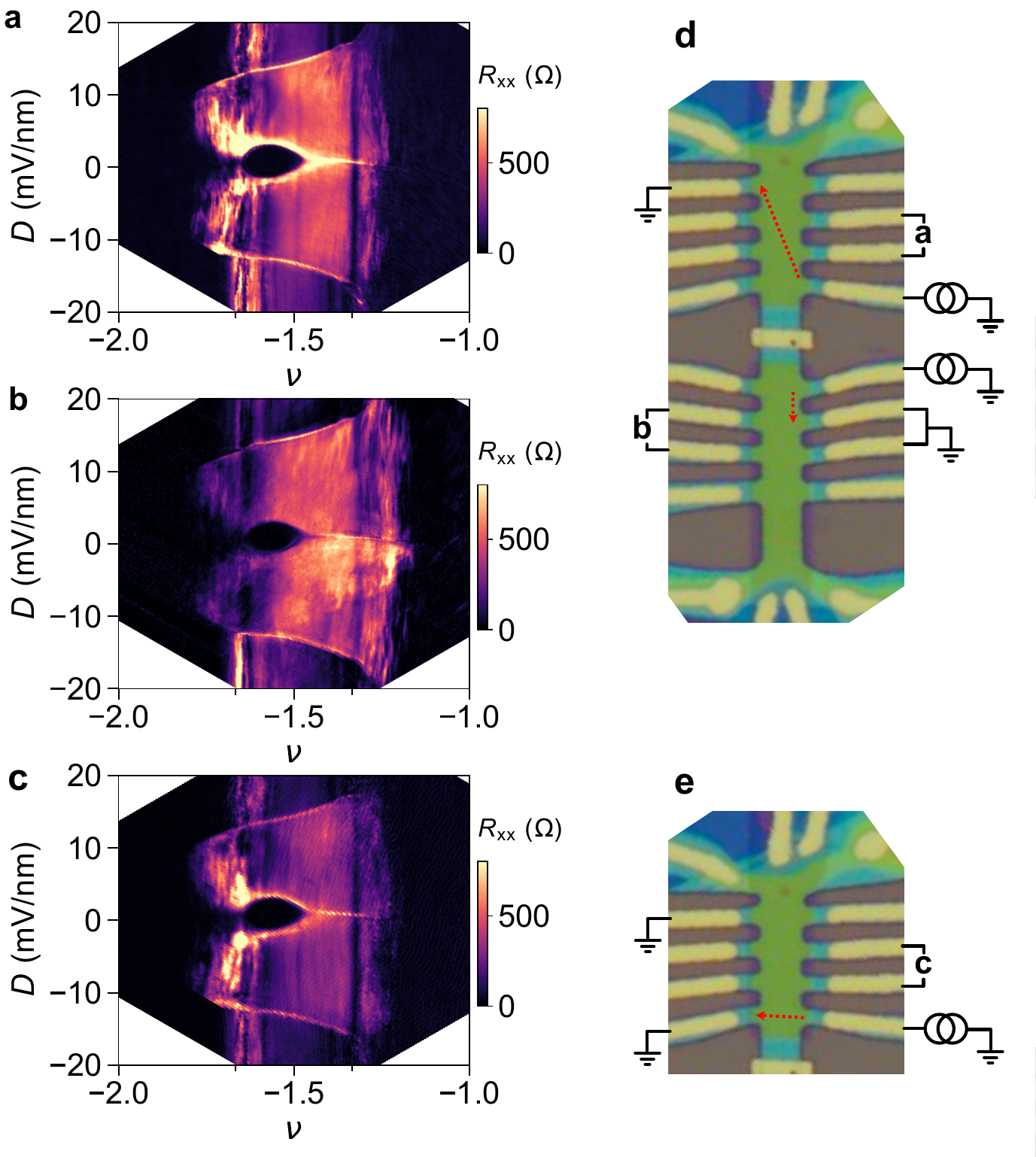}
\caption{\label{fig:Rxxtopandbottom} \textbf{$\vert$ \RIQHE~state and measurement configuration. a, b,} and \textbf{c,} $\Rxx$ versus $\nu$ and $D$ at $B=12~$T and $T=10~$mK. \textbf{d,} optical micrograph of the whole device, including the measurement configurations corresponding to \textbf{a} and \textbf{b}. The red dashed arrows indicate the direction of current flow in the device for each measurement. \textbf{e,} micrograph of the top part of the device with the measurement configuration and corresponding current flow of \textbf{a}.
}
\end{figure}

 The measurements were performed in a dry dilution refrigerator with base temperature 9~mK (and achieved base electron temperatures of 11~mK in previous experiments~\cite{LeBreton2022}), under high magnetic fields (up to 14~T) obtained with a superconducting magnet. The measurement lines used for the 4-point conductance measurements were heavily filtered ($1~$k$\Omega$, $300~$nF) at the mixing chamber plate of the dilution refrigerator. In most of the measurements, a cold ground was used as a current drain. We use lock-in amplifiers with measurement frequency below 10~Hz. The temperature dependence measurements were obtained by setting the fridge temperature to a set value, and waiting between 30 and 60 minutes before starting the top gate / back gate sweeps. Several measurement configurations were used, including changing the drain and source contacts to check for potential anisotropies as well as thermal cycles of the sample. For each configuration and cooldown, the reentrant state was observed. This is illustrated in Fig.~\ref{fig:Rxxtopandbottom}, showing the measurement of the ~\RIQHE~pocket in the two parts of the device, with different orientation of the current flow. In the measurements shown in the main text, the bottom part of the device was left floating.

 \section{APPENDIX C: ADDITIONAL DATA}

\subsection{Daughter states}

\begin{figure}[h!]

\begin{subfigure}{0.48\textwidth}
\centering
\includegraphics[width=0.98\textwidth]{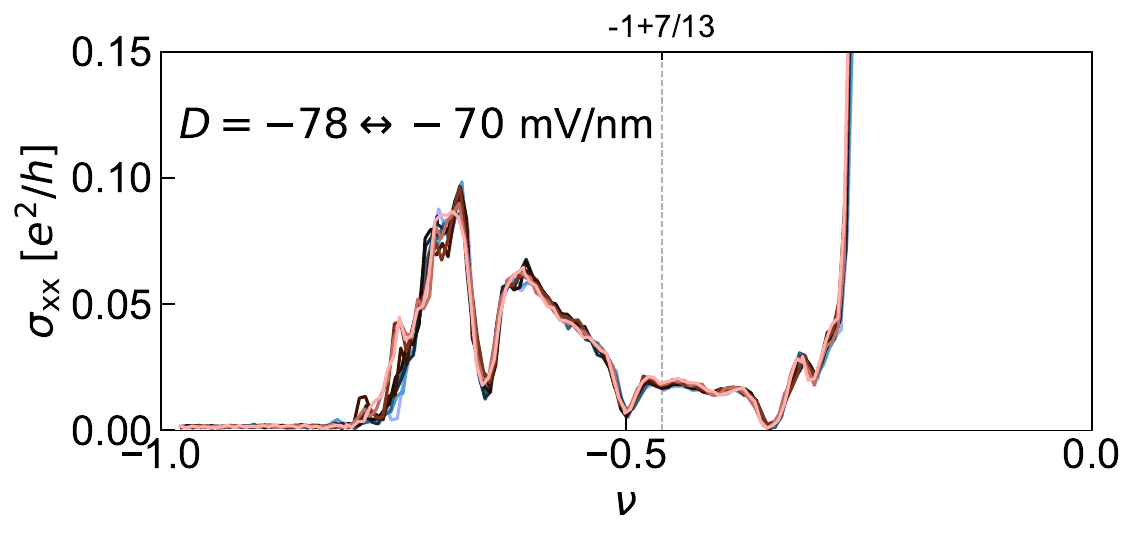}
\end{subfigure}\\
\begin{subfigure}{0.48\textwidth}
\centering
\includegraphics[width=0.98\textwidth]{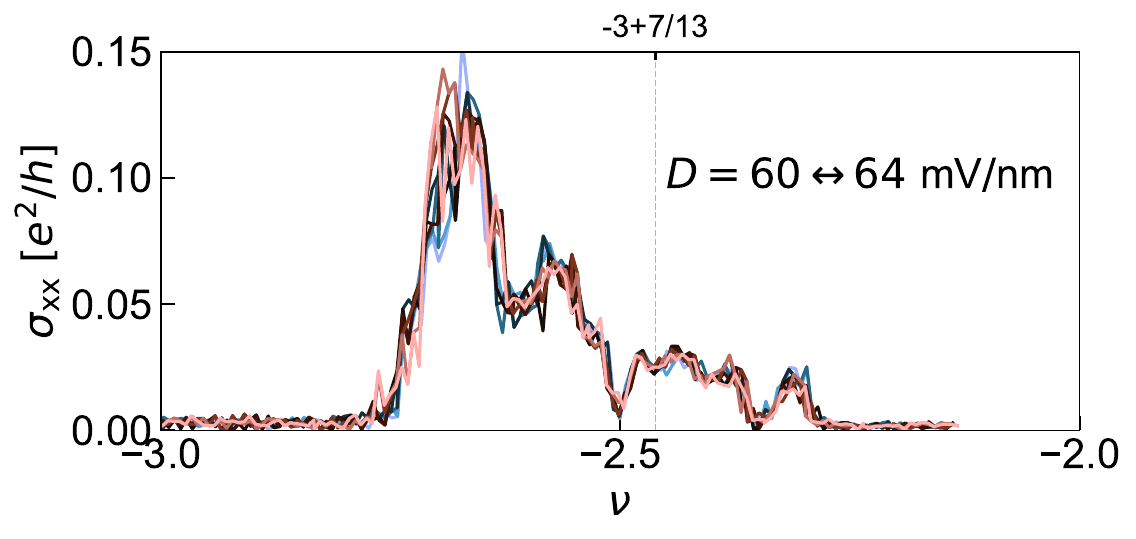}
\end{subfigure}%
\caption{\label{fig:daughterstates} \textbf{$\vert$ Daughter states near half-filling.} Top: $\sigmaxx$ versus $\nu$ between $\nu=-1$ and $\nu=0$ at $B=12~$T, for $D$ ranging from $-78~$mV$/$nm (light blue) to $-70~$mV$/$nm (light red). Bottom: $\sigmaxx$ versus $\nu$ between $\nu=-3$ and $\nu=-2$ at $B=12~$T, for $D$ ranging from $60~$mV$/$nm (light blue) to $64~$mV$/$nm (light red). The vertical dashed lines indicate the daughter states at $\nu=-1+7/13$ (top) and $\nu=-3+7/13$ (bottom).
}
\end{figure}

Even-denominator fractional QH states are expected to be accompanied by a sequence of odd-denominator states, called Levin-Halperin daughter states, which characterize their underlying topology~\cite{Levin2009}. The daughter states in the zero-energy LL of BLG were previously hinted in ref.~\cite{Li2017}, and formally identified in a recent work~\cite{Kumar2025}, allowing a more accurate prediction of their wave-function. The data of Fig.~\ref{fig1}c shows very shallow vertical $\sigmaxx$ minima next to those at $\nu=-1/2$ and $\nu=-5/2$. Fig.~\ref{fig:daughterstates} shows linecuts of $\sigmaxx$ around $\nu=-1/2$ and $\nu=-5/2$, at finite displacement field, displaying weak but consistent local minima matching $\nu=-1+7/13$ and $\nu=-3+7/13$. These are in agreement with the results of ref.~\cite{Kumar2025}, suggesting a Pfaffian state at $\nu=-1/2$ and $\nu=-5/2$.

\subsection{Temperature dependence}

\begin{figure}[ht]
\centering
\includegraphics[width=0.40\textwidth]{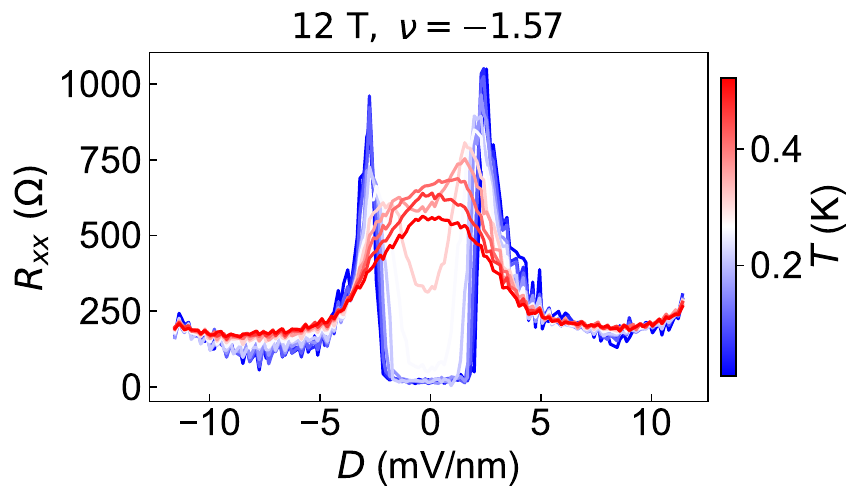}
\caption{\label{fig:RxxvsD-12T} \textbf{$\vert$ $(D,T)$ dependence at $B=12~$T.} $\Rxx$ versus $D$ and at $B=12~$T and $\nu=-1.57$, for $T$ ranging from 10~mK (blue) to 521~mK (red).
}
\end{figure}

\begin{figure}[ht]
\centering
\includegraphics[width=0.49\textwidth]{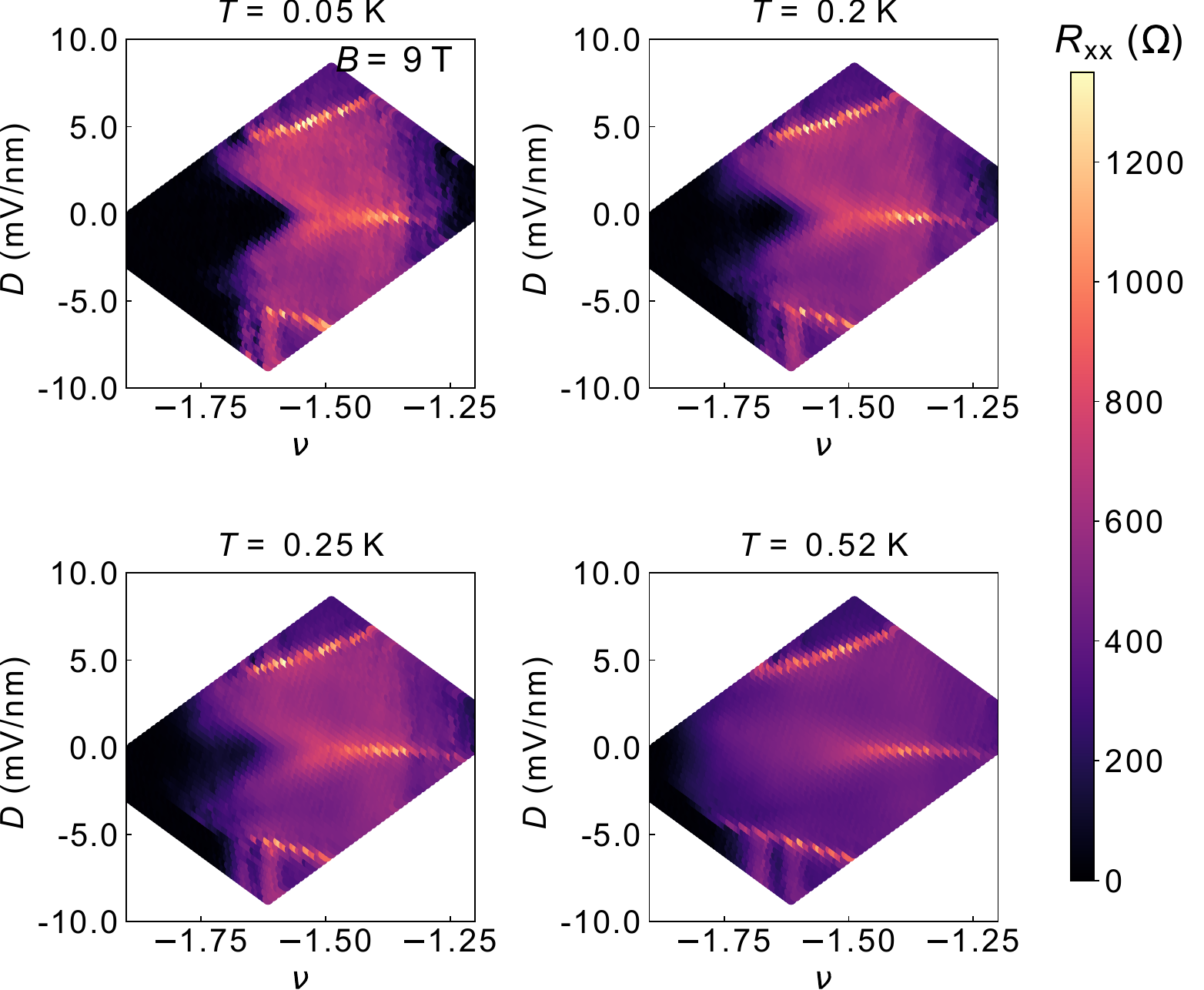}
\caption{\label{fig:RxxvsT-9T} \textbf{$\vert$ Temperature dependence at $B=9~$T.} $\Rxx$ versus $D$ and $\nu$ at $B=9~$T, for $T$ ranging from 50~mK (top left) to 520~mK (bottom right).
}
\end{figure}

\begin{figure}[ht]
\centering
\includegraphics[width=0.49\textwidth]{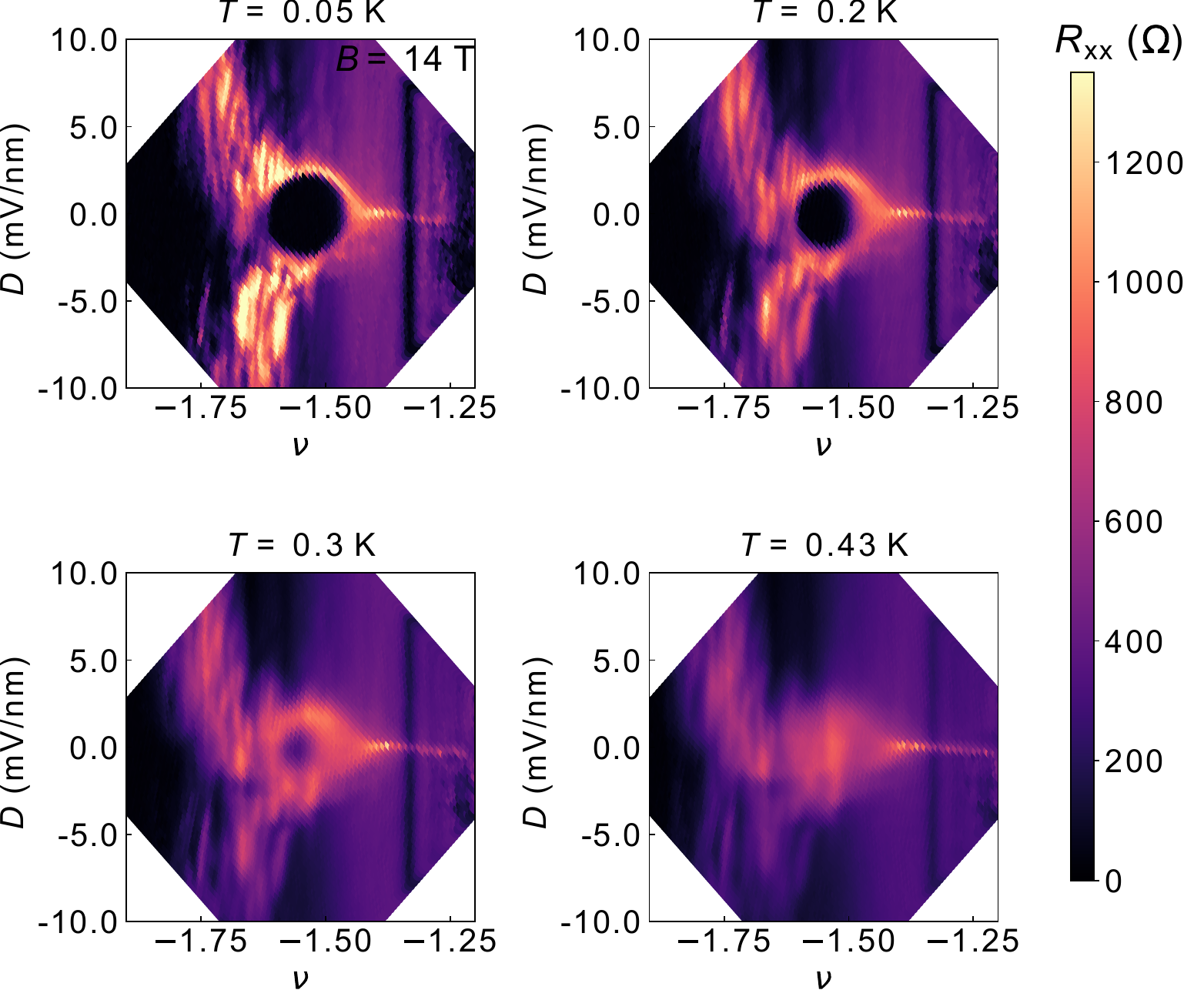}
\caption{\label{fig:RxxvsT-14T} \textbf{$\vert$ Temperature dependence at $B=14~$T.} $\Rxx$ versus $D$ and $\nu$ at $B=14~$T, for $T$ ranging from 50~mK (top left) to 430~mK (bottom right).
}
\end{figure}

The data shown in Figs.~\ref{fig3:Tdep} was obtained by measuring $\Rxx$ versus $\nu$ and $D$ in the vicinity of the reentrant state between $10~$mK and at least $500~$mK, with temperature steps of typically $50~$mK, for all investigated magnetic fields. The measurements were performed by fixing the temperature of our dilution refrigerator to increasingly high values, and included a $30-60$ minutes thermalization time after changing the temperature. Fig.~\ref{fig:RxxvsD-12T} shows line cuts at $\nu=-1.57$ of the $B=12~$T data of Fig.~\ref{fig3:Tdep}, highlighting the sharp $\Rxx$ peaks surrounding the \RIQHE~pocket which gradually disappear as $T$ is increased, giving rise to a smooth $\Rxx$ maximum at $D=0$ at high temperature. Fig.~\ref{fig:RxxvsT-9T} and Fig.~\ref{fig:RxxvsT-14T} show typical evolution of the $\Rxx$ maps with temperature at (respectively) $B=9~$T and $B=14~$T. Comparing the two highlights the presence of the soft local maximum at the center of the \RIQHE~pocket for larger magnetic fields. In addition, Fig.~\ref{fig:RxxvsT-9T} and Fig.~\ref{fig:RxxvsT-14T} demonstrate that the features in $\Rxx$ not related to \RIQHE~(minima at fractional filling factors, and inter sub-LLs transition lines) are less strongly affected by the temperature.

\subsection{Magnetic field dependence}

\begin{figure}[h!]
\centering
\includegraphics[width=0.48\textwidth]{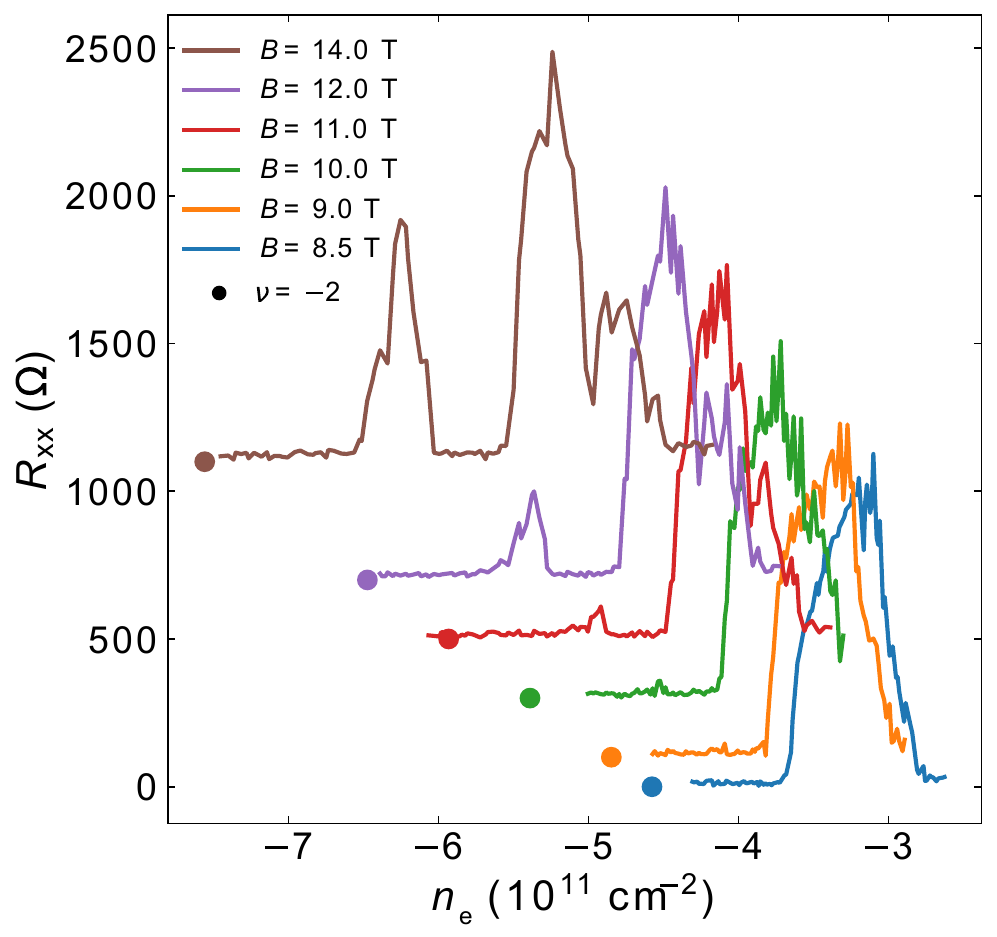}
\caption{\label{fig:RxxvsBandn} \textbf{$\vert$ Magnetic field dependence: plots versus carrier density.} Measured $\Rxx$ at $D=0~$ versus $\nel$, for $B$ ranging from $8.5~$T (blue) to $14~$T (brown). The curves are shifted vertically by $200~\Omega/$T for clarity. The filled circles indicate the position of $\nu=-2$ for each magnetic field (same vertical shift).
}
\end{figure}

Fig.~\ref{fig4:Bdep} shows the shift of the \RIQHE~state towards $\nu=-3/2$ as $B$ is increased. This shift could correspond to a fixed position of the \RIQHE~state in carrier density $\nel$, independent of $B$. We disprove this hypothesis in Fig.~\ref{fig:RxxvsBandn} by plotting the linecuts of $\Rxx$ at $D=0$ versus $\nel$ for all investigated magnetic fields: the position of the reentrant state clearly shifts to larger negative $\nel$ as $B$ increase. 


\begin{figure}[ht]
\centering
\includegraphics[width=0.48\textwidth]{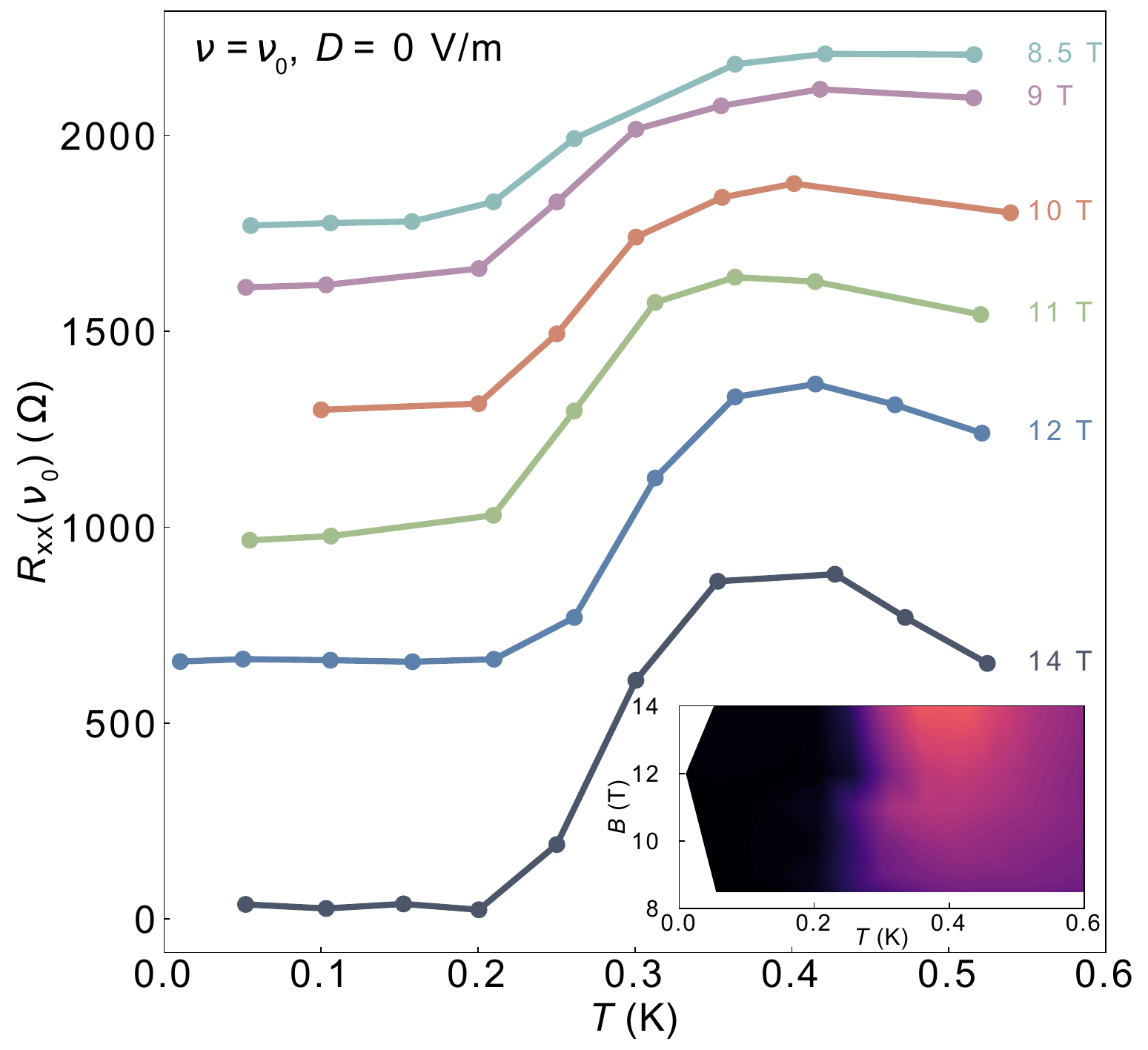}
\caption{\label{fig:RxxvsTandB-linecuts} \textbf{$\vert$ Temperature threshold.} Temperature dependance of $R_\mathrm{xx}$ in the center of the \RIQHE~state ($D=0~$mV$/$nm, $\nu=\nu_0$), for magnetic fields ranging from $B=8.5~$T (teal) to $B=14~$T (dark blue). The curves are shifted vertically by $300~\Omega/$T for clarity. Inset: 2D  map representation of the data (same color scale as Fig.~\ref{fig4:Bdep}).
}
\end{figure}

Fig.~\ref{fig:RxxvsTandB-linecuts} plots the dependence of $R_\mathrm{xx}$ in the center of the reentrant state ($\nu=\nu_0$, $D=0$) with temperature, for the different magnetic fields shown in Fig.~\ref{fig4:Bdep}. At low magnetic field ($8.5~$T, top curve), $R_\mathrm{xx}$ increases smoothly with temperature above a threshold of approximatively $200~$mK. At high field ($B=14~$T, bottom curve), the $R_\mathrm{xx}$ increase is significantly sharper and is followed by a local maximum around $400~$mK. The data shown in Fig.~\ref{fig4:Bdep}h is obtained from the $T$-derivative of this data.

\subsection{Data for positive $\nu$}

\begin{figure}[ht]
\centering
\includegraphics[width=0.48\textwidth]{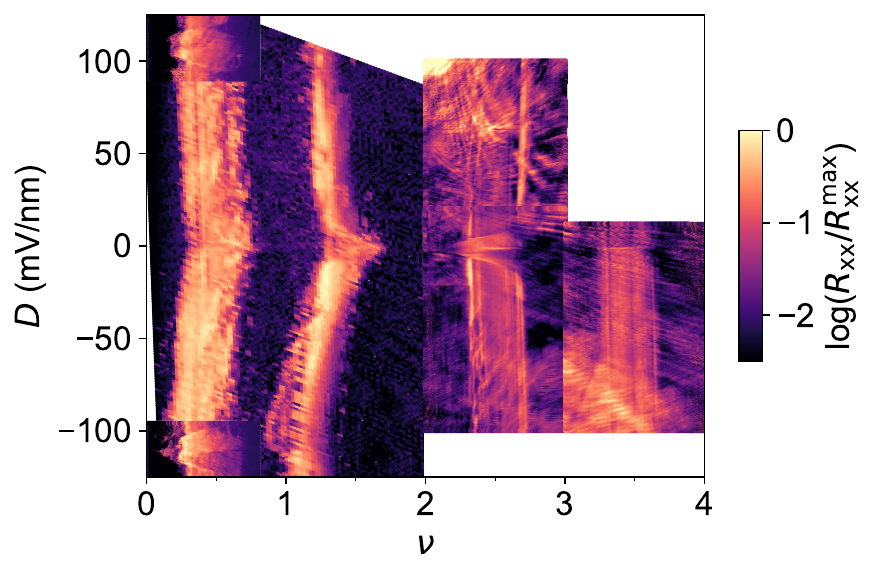}
\caption{\label{fig:electronside} \textbf{$\vert$ Measurements at positive filling factors.} Measured $\Rxx$ (normalized log scale) at $B=12~$T, $T=10~$mK, versus $\nu$ and $D$.
}
\end{figure}

Fig.~\ref{fig:electronside} shows the measurement of $\Rxx$ versus $\nu$ and $D$ at $B=12~$T and $T=10~$mK, for $\nu$ ranging from 0 to $+4$. While the data is significantly noisier than on the hole side, several fractions can be observed, including $\nu=+7/2$. However, no clear feature similar to the \RIQHE~state observed around $\nu=-3/2$ is observed on the electron side.

\section{APPENDIX D: GINZBURG-LANDAU MODEL}
\label{sec:standalone-phenomenology}

\begin{figure*}[ht]
\centering
\includegraphics[width=0.99\textwidth]{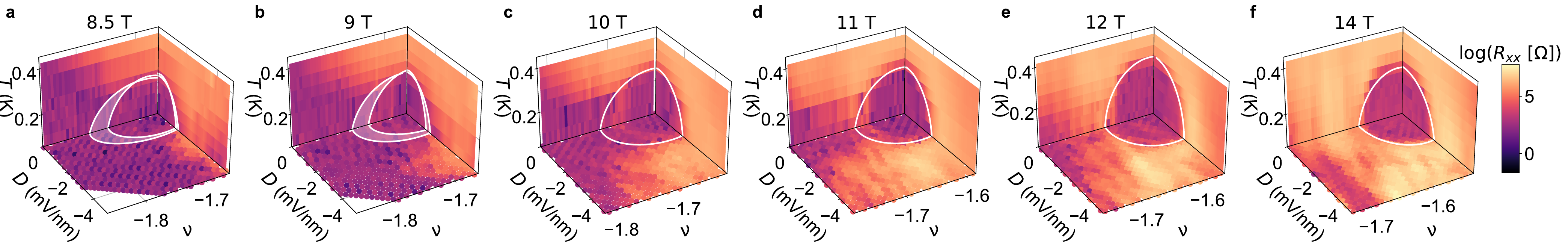}
\caption{\label{figsup:plots3DdiffB} \textbf{$\vert$ G-L analysis at different magnetic fields. a-f,} $R_\mathrm{xx}$ (in log scale) versus $\nu$, $D$, and $T$, for magnetic fields ranging from $B=8.5~$T (\textbf{a}) to $B=14~$T (\textbf{f}). The $D$ and $T$ ranges are the same in all panels. The $\nu$ range is $\left[\nu_0-0.19,\nu_0+0.01 \right]$, with $\nu_0$ obtained from the G-L fits. The white lines are G-L calculations based on the fits and manual adjustements of the $\Rxx=100~\Omega$ boundary for each magnetic field. The color scale is the same for all panels, indicated on the right of panel \textbf{f}.
}
\end{figure*}

\subsection{Physical picture}

The reentrant state appears where the $\vert n=1,K,\downarrow\rangle$ and $\vert n=1,K',\downarrow\rangle$ sub-LLs cross, and disappears as the displacement field polarizes the system into one of them. Localization is therefore strongest near valley balance. A natural route to such localization is a charge modulation, possibly pinned by disorder: as in conventional \RIQHE~states~\cite{Lewis2005,Deng2012}, the carriers of the partially filled sub-LL are then immobile, and only the filled lower LLs carry the Hall current. We do not assume a specific stripe, bubble or crystal structure. The key additional ingredient is that this modulation competes with a polarization into either $K$ or $K'$ sub-LLs: the more polarized the system, the more costly the modulation.

\subsection{Free energy}

Let $\psi_Q$ denote the complex Fourier amplitude of the charge modulation and $\rho_Q=|\psi_Q|^2$ its intensity.
We define the valley polarization as $P=(N_K-N_{K'})/(N_K+N_{K'})$.
The field $h(D,B)$ favors one valley over the other and vanishes at the balance point $D_{\mathrm{bal}}(B)$, with $h\simeq\kappa_D(D-D_{\mathrm{bal}})$ nearby.
$D_{\mathrm{bal}}(B)$ is not necessarily zero, due to device asymmetry, remote hopping, or exchange with filled levels.
To describe how valley polarization changes the energy cost of a charge modulation, we write the free energy per active electron as
\begin{equation}
f=\bigl[r(\nu,D,T)+\lambda_1P+\lambda_2P^2\bigr]\rho_Q
 +u\rho_Q^2+\frac{P^2}{2\chi}-\frac{hP}{2}.
 \label{eq:GL-free-energy}
\end{equation}
Here $r$ is the intrinsic cost of forming the modulation, $u>0$ ensures stability, and $\chi$ is the polarization susceptibility. The coupling $\lambda_2>0$ encodes the competition: polarization toward either valley raises the cost of the modulation. The odd coupling $\lambda_1$ would vanish if the two valleys were exactly equivalent; it is allowed in the device and simply shifts the optimum away from exact balance.

\subsection{Origin of the pocket}

In the unmodulated state the polarization follows the field, $P=\chi h/2$. 
Substituting this polarization into Eq.~\eqref{eq:GL-free-energy} gives the coefficient of $\rho_Q$:
\begin{equation}
r_{\mathrm{eff}}=r+\frac{\lambda_1\chi}{2}h+\frac{\lambda_2\chi^2}{4}h^2
 \label{eq:GL-reff}
\end{equation}
For simplicity, we assume a continuous onset of charge modulation, corresponding to $r_{\rm eff}=0$. For a triangular modulation, three ordering wave vectors satisfying $\mathbf{Q}_1+\mathbf{Q}_2+\mathbf{Q}_3=0$ allow a cubic invariant in the modulation amplitudes, which can drive a first-order transition at the mean field level~\cite{Moessner1996}. The present transport measurements do not distinguish between these possibilities. The polarization contribution to $r_{\rm eff}$ is smallest at $D=D_{\rm bal}-\lambda_1/(\lambda_2\chi\kappa_D)$. The center $D_0$ of the fitted pocket can differ from this value because $r$ itself can depend on $D$.
At $D=D_0$, we expand the modulation cost about a smooth minimum at filling $\nu_0$. The linear term in $\nu-\nu_0$ therefore vanishes. For the temperature dependence, we use a $T^2$ term to describe the observed contraction of the pocket on warming. Thus $r(\nu,D_0,T)\simeq r_0+\alpha_\nu(\nu-\nu_0)^2+\alpha_T T^2$, with $\alpha_\nu,\alpha_T>0$. Expanding also in $D-D_0$ and setting $r_{\rm eff}=0$ gives:
\begin{equation}
 \Tapex^2-T^2=C_\nu\Delta\nu^2+C_D\Delta D^2
 +2C_{\nu D}\Delta\nu\,\Delta D,
 \label{eq:GL-boundary}
\end{equation}
with $\Delta\nu=\nu-\nu_0$ and $\Delta D=D-D_0$. The polarization mechanism contributes $\lambda_2\chi^2\kappa_D^2/(4\alpha_T)$ to the curvature $C_D$; the $\nu$ curvature $C_\nu$ and the small tilt $C_{\nu D}$ come from direct dependences of $r$ on $\nu$ and $D$. Layer asymmetry allows the mixed term, which is odd under $\Delta D\to-\Delta D$. The field minimizing the modulation cost then varies with filling as $D_{\rm opt}=D_0-(C_{\nu D}/C_D)\Delta\nu$. At fixed temperature, the boundary is an ellipse in the $(\nu,D)$ plane, which shrinks and vanishes at $\Tapex$.

\subsection{Prediction: suppressed polarizability}

Beyond the pocket shape, the coupling makes a direct prediction. At balance
(with $\lambda_1=0$), the polarization response inside the modulated state is
\begin{equation}
 \frac{dP}{dh}=\frac{1}{2\bigl(\chi^{-1}+2\lambda_2\rho_Q\bigr)}
 <\frac{\chi}{2},
 \label{eq:GL-polarizability}
\end{equation}
\textit{i.e.}, the reentrant state should be less polarizable than its surroundings. This can be tested with valley/layer-sensitive capacitance measurements~\cite{Hunt2017,Zibrov2017}.

\subsection{Comparison with the data}

\begin{figure}[ht]
\centering
\includegraphics[width=0.48\textwidth]{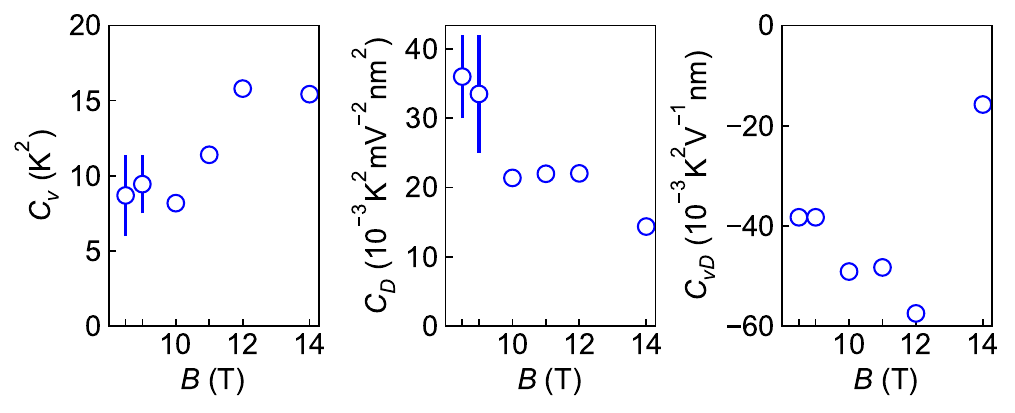}
\caption{\label{figsup:CnuCDCnuD} \textbf{$\vert$ Extracted Ginzburg-Landau parameters.} $C_\nu$ (left), $C_D$ (center), and $C_{\nu D}$ (right), obtained from the G-L analysis, versus magnetic field. The error bars for $B\leq9~$T correspond to the two different adjustments shown in Fig.~\ref{fig4:Bdep}.
}
\end{figure}

Transport does not measure $r_{\mathrm{eff}}$ directly. We assume that, close to $r_{\mathrm{eff}}=0$, a contour of constant resistance follows the same local $(\nu,D,T)$ dependence as Eq.~\eqref{eq:GL-boundary}. We thus take the $R_{xx}=100~\Omega$ contour as the boundary, and fit it with Eq.~\eqref{eq:GL-boundary}. As illustrated in Fig.~\ref{fig3:Tdep}, jointly fitting the $(\nu,D)$ ellipses at two different temperatures for a given magnetic field fixes all parameters of Eq.~\eqref{eq:GL-boundary}, allowing to predict the full $(\nu,D,T)$ dependence of the boundary. The choice of threshold affects the fitted $\Tapex$ and curvatures but not the form of Eq.~\eqref{eq:GL-boundary}.
Fig.~\ref{figsup:plots3DdiffB} summarizes the G-L analysis of the $(\nu,D,T)$ dependence of the \RIQHE~pocket for all investigated magnetic fields. The model reproduces very well the data, even at lower fields ($B\leq9~$T) where the \RIQHE~pocket does not close in $\nu$, but does close in $(D,T)$.

The $B$ dependence of the extracted $C_\nu$, $C_D$, as well as the tilt $C_{\nu D}$, are shown in Fig.~\ref{figsup:CnuCDCnuD}. $C_\nu$ and $C_D$ can be interpreted in terms of filling factor and displacement field stiffnesses. Taking $C_\nu$ as an example, for a given $T_0$, a large $C_\nu$ leads to a smaller filling factor extension of the charge order pocket at low temperature, which shrinks more slowly as the temperature is increased. A small $C_\nu$, oppositely, leads to a larger $\nu$ extension, which shrinks faster with increasing $T$. The $B$ evolution plotted in Fig.~\ref{figsup:CnuCDCnuD} shows that increasing the magnetic field tends to increase the $\nu$ stiffness and decrease the $D$ stiffness. Combining this with $T_0$ leads to the decreasing (resp. increasing) extensions in $\nu$ (resp. $D$) shown in Fig.~\ref{fig5-nuDspanvsB}. The $B$ dependence of the tilt $C_{\nu D}$ is less clear, with a marked outlier value at $14~$T. Nonetheless, all extracted values of $C_{\nu D}$ are finite and negative, confirming the observed tilt of the G-L ellipse.

\subsection{Further tests and scope}

Besides the polarizability, the charge modulation picture predicts a microwave pinning resonance and a nonlinear depinning threshold within the pocket~\cite{Lewis2005,Wang2015}, and Corbino measurements~\cite{Polshyn2018,Zeng2019} should show vanishing bulk conduction. Together, these would distinguish the proposed mechanism from others producing a similarly shaped resistance pocket. Microscopic calculations of $h(D,B)$, $\chi$ and the modulation cost would fix the G-L coefficients from first principles; no such calculation is currently available, so the coefficients here are phenomenological.

The model is local in $(\nu,D,T)$ at fixed magnetic field. It does not describe how the pocket center moves with $B$, and transport alone does not identify the texture of the localized state. Within this range, 
Eq.~\eqref{eq:GL-boundary} describes the measured resistance contours. Eq.~\eqref{eq:GL-polarizability} gives an independent test of the proposed coupling: the valley polarizability should be reduced at balance if charge modulation develops.

 \newpage
\bibliography{biblio}

\begin{thebibliography}{45}%
\makeatletter
\providecommand \@ifxundefined [1]{%
 \@ifx{#1\undefined}
}%
\providecommand \@ifnum [1]{%
 \ifnum #1\expandafter \@firstoftwo
 \else \expandafter \@secondoftwo
 \fi
}%
\providecommand \@ifx [1]{%
 \ifx #1\expandafter \@firstoftwo
 \else \expandafter \@secondoftwo
 \fi
}%
\providecommand \natexlab [1]{#1}%
\providecommand \enquote  [1]{``#1''}%
\providecommand \bibnamefont  [1]{#1}%
\providecommand \bibfnamefont [1]{#1}%
\providecommand \citenamefont [1]{#1}%
\providecommand \href@noop [0]{\@secondoftwo}%
\providecommand \href [0]{\begingroup \@sanitize@url \@href}%
\providecommand \@href[1]{\@@startlink{#1}\@@href}%
\providecommand \@@href[1]{\endgroup#1\@@endlink}%
\providecommand \@sanitize@url [0]{\catcode `\\12\catcode `\$12\catcode `\&12\catcode `\#12\catcode `\^12\catcode `\_12\catcode `\%12\relax}%
\providecommand \@@startlink[1]{}%
\providecommand \@@endlink[0]{}%
\providecommand \url  [0]{\begingroup\@sanitize@url \@url }%
\providecommand \@url [1]{\endgroup\@href {#1}{\urlprefix }}%
\providecommand \urlprefix  [0]{URL }%
\providecommand \Eprint [0]{\href }%
\providecommand \doibase [0]{http://dx.doi.org/}%
\providecommand \selectlanguage [0]{\@gobble}%
\providecommand \bibinfo  [0]{\@secondoftwo}%
\providecommand \bibfield  [0]{\@secondoftwo}%
\providecommand \translation [1]{[#1]}%
\providecommand \BibitemOpen [0]{}%
\providecommand \bibitemStop [0]{}%
\providecommand \bibitemNoStop [0]{.\EOS\space}%
\providecommand \EOS [0]{\spacefactor3000\relax}%
\providecommand \BibitemShut  [1]{\csname bibitem#1\endcsname}%
\let\auto@bib@innerbib\@empty
\bibitem [{\citenamefont {Wigner}(1934)}]{Wigner1934}%
  \BibitemOpen
  \bibfield  {author} {\bibinfo {author} {\bibfnamefont {E.}~\bibnamefont {Wigner}},\ }\href {\doibase 10.1103/PhysRev.46.1002} {\bibfield  {journal} {\bibinfo  {journal} {Physical Review}\ }\textbf {\bibinfo {volume} {46}},\ \bibinfo {pages} {1002} (\bibinfo {year} {1934})}\BibitemShut {NoStop}%
\bibitem [{\citenamefont {Andrei}\ \emph {et~al.}(1988)\citenamefont {Andrei}, \citenamefont {Deville}, \citenamefont {Glattli}, \citenamefont {Williams}, \citenamefont {Paris},\ and\ \citenamefont {Etienne}}]{Andrei1988}%
  \BibitemOpen
  \bibfield  {author} {\bibinfo {author} {\bibfnamefont {E.~Y.}\ \bibnamefont {Andrei}}, \bibinfo {author} {\bibfnamefont {G.}~\bibnamefont {Deville}}, \bibinfo {author} {\bibfnamefont {D.~C.}\ \bibnamefont {Glattli}}, \bibinfo {author} {\bibfnamefont {F.~I.~B.}\ \bibnamefont {Williams}}, \bibinfo {author} {\bibfnamefont {E.}~\bibnamefont {Paris}}, \ and\ \bibinfo {author} {\bibfnamefont {B.}~\bibnamefont {Etienne}},\ }\href {\doibase 10.1103/PhysRevLett.60.2765} {\bibfield  {journal} {\bibinfo  {journal} {Physical Review Letters}\ }\textbf {\bibinfo {volume} {60}},\ \bibinfo {pages} {2765} (\bibinfo {year} {1988})}\BibitemShut {NoStop}%
\bibitem [{\citenamefont {Willett}\ \emph {et~al.}(1988)\citenamefont {Willett}, \citenamefont {Stormer}, \citenamefont {Tsui}, \citenamefont {Pfeiffer}, \citenamefont {West},\ and\ \citenamefont {Baldwin}}]{Willett1988}%
  \BibitemOpen
  \bibfield  {author} {\bibinfo {author} {\bibfnamefont {R.~L.}\ \bibnamefont {Willett}}, \bibinfo {author} {\bibfnamefont {H.~L.}\ \bibnamefont {Stormer}}, \bibinfo {author} {\bibfnamefont {D.~C.}\ \bibnamefont {Tsui}}, \bibinfo {author} {\bibfnamefont {L.~N.}\ \bibnamefont {Pfeiffer}}, \bibinfo {author} {\bibfnamefont {K.~W.}\ \bibnamefont {West}}, \ and\ \bibinfo {author} {\bibfnamefont {K.~W.}\ \bibnamefont {Baldwin}},\ }\href {\doibase 10.1103/PhysRevB.38.7881} {\bibfield  {journal} {\bibinfo  {journal} {Physical Review B}\ }\textbf {\bibinfo {volume} {38}},\ \bibinfo {pages} {7881} (\bibinfo {year} {1988})}\BibitemShut {NoStop}%
\bibitem [{\citenamefont {Koulakov}\ \emph {et~al.}(1996)\citenamefont {Koulakov}, \citenamefont {Fogler},\ and\ \citenamefont {Shklovskii}}]{Koulakov1996}%
  \BibitemOpen
  \bibfield  {author} {\bibinfo {author} {\bibfnamefont {A.~A.}\ \bibnamefont {Koulakov}}, \bibinfo {author} {\bibfnamefont {M.~M.}\ \bibnamefont {Fogler}}, \ and\ \bibinfo {author} {\bibfnamefont {B.~I.}\ \bibnamefont {Shklovskii}},\ }\href {\doibase 10.1103/PhysRevLett.76.499} {\bibfield  {journal} {\bibinfo  {journal} {Physical Review Letters}\ }\textbf {\bibinfo {volume} {76}},\ \bibinfo {pages} {499} (\bibinfo {year} {1996})}\BibitemShut {NoStop}%
\bibitem [{\citenamefont {Moessner}\ and\ \citenamefont {Chalker}(1996)}]{Moessner1996}%
  \BibitemOpen
  \bibfield  {author} {\bibinfo {author} {\bibfnamefont {R.}~\bibnamefont {Moessner}}\ and\ \bibinfo {author} {\bibfnamefont {J.~T.}\ \bibnamefont {Chalker}},\ }\href {\doibase 10.1103/PhysRevB.54.5006} {\bibfield  {journal} {\bibinfo  {journal} {Physical Review B}\ }\textbf {\bibinfo {volume} {54}},\ \bibinfo {pages} {5006} (\bibinfo {year} {1996})}\BibitemShut {NoStop}%
\bibitem [{\citenamefont {Cooper}\ \emph {et~al.}(1999)\citenamefont {Cooper}, \citenamefont {Lilly}, \citenamefont {Eisenstein}, \citenamefont {Pfeiffer},\ and\ \citenamefont {West}}]{Cooper1999}%
  \BibitemOpen
  \bibfield  {author} {\bibinfo {author} {\bibfnamefont {K.~B.}\ \bibnamefont {Cooper}}, \bibinfo {author} {\bibfnamefont {M.~P.}\ \bibnamefont {Lilly}}, \bibinfo {author} {\bibfnamefont {J.~P.}\ \bibnamefont {Eisenstein}}, \bibinfo {author} {\bibfnamefont {L.~N.}\ \bibnamefont {Pfeiffer}}, \ and\ \bibinfo {author} {\bibfnamefont {K.~W.}\ \bibnamefont {West}},\ }\href {\doibase 10.1103/PhysRevB.60.R11285} {\bibfield  {journal} {\bibinfo  {journal} {Physical Review B}\ }\textbf {\bibinfo {volume} {60}},\ \bibinfo {pages} {R11285} (\bibinfo {year} {1999})}\BibitemShut {NoStop}%
\bibitem [{\citenamefont {Eisenstein}\ \emph {et~al.}(2002)\citenamefont {Eisenstein}, \citenamefont {Cooper}, \citenamefont {Pfeiffer},\ and\ \citenamefont {West}}]{Eisenstein2002}%
  \BibitemOpen
  \bibfield  {author} {\bibinfo {author} {\bibfnamefont {J.~P.}\ \bibnamefont {Eisenstein}}, \bibinfo {author} {\bibfnamefont {K.~B.}\ \bibnamefont {Cooper}}, \bibinfo {author} {\bibfnamefont {L.~N.}\ \bibnamefont {Pfeiffer}}, \ and\ \bibinfo {author} {\bibfnamefont {K.~W.}\ \bibnamefont {West}},\ }\href {\doibase 10.1103/PhysRevLett.88.076801} {\bibfield  {journal} {\bibinfo  {journal} {Physical Review Letters}\ }\textbf {\bibinfo {volume} {88}},\ \bibinfo {pages} {076801} (\bibinfo {year} {2002})}\BibitemShut {NoStop}%
\bibitem [{\citenamefont {Lilly}\ \emph {et~al.}(1999)\citenamefont {Lilly}, \citenamefont {Cooper}, \citenamefont {Eisenstein}, \citenamefont {Pfeiffer},\ and\ \citenamefont {West}}]{Lilly1999}%
  \BibitemOpen
  \bibfield  {author} {\bibinfo {author} {\bibfnamefont {M.~P.}\ \bibnamefont {Lilly}}, \bibinfo {author} {\bibfnamefont {K.~B.}\ \bibnamefont {Cooper}}, \bibinfo {author} {\bibfnamefont {J.~P.}\ \bibnamefont {Eisenstein}}, \bibinfo {author} {\bibfnamefont {L.~N.}\ \bibnamefont {Pfeiffer}}, \ and\ \bibinfo {author} {\bibfnamefont {K.~W.}\ \bibnamefont {West}},\ }\href {\doibase 10.1103/PhysRevLett.82.394} {\bibfield  {journal} {\bibinfo  {journal} {Physical Review Letters}\ }\textbf {\bibinfo {volume} {82}},\ \bibinfo {pages} {394} (\bibinfo {year} {1999})}\BibitemShut {NoStop}%
\bibitem [{\citenamefont {Du}\ \emph {et~al.}(1999)\citenamefont {Du}, \citenamefont {Tsui}, \citenamefont {Stormer}, \citenamefont {Pfeiffer}, \citenamefont {Baldwin},\ and\ \citenamefont {West}}]{Du1999}%
  \BibitemOpen
  \bibfield  {author} {\bibinfo {author} {\bibfnamefont {R.~R.}\ \bibnamefont {Du}}, \bibinfo {author} {\bibfnamefont {D.~C.}\ \bibnamefont {Tsui}}, \bibinfo {author} {\bibfnamefont {H.~L.}\ \bibnamefont {Stormer}}, \bibinfo {author} {\bibfnamefont {L.~N.}\ \bibnamefont {Pfeiffer}}, \bibinfo {author} {\bibfnamefont {K.~W.}\ \bibnamefont {Baldwin}}, \ and\ \bibinfo {author} {\bibfnamefont {K.~W.}\ \bibnamefont {West}},\ }\href {\doibase 10.1016/S0038-1098(98)00578-X} {\bibfield  {journal} {\bibinfo  {journal} {Solid State Communications}\ }\textbf {\bibinfo {volume} {109}},\ \bibinfo {pages} {389} (\bibinfo {year} {1999})}\BibitemShut {NoStop}%
\bibitem [{\citenamefont {Chen}\ \emph {et~al.}(2019)\citenamefont {Chen}, \citenamefont {Ribeiro-Palau}, \citenamefont {Yang}, \citenamefont {Watanabe}, \citenamefont {Taniguchi}, \citenamefont {Hone}, \citenamefont {Goerbig},\ and\ \citenamefont {Dean}}]{Chen2019}%
  \BibitemOpen
  \bibfield  {author} {\bibinfo {author} {\bibfnamefont {S.}~\bibnamefont {Chen}}, \bibinfo {author} {\bibfnamefont {R.}~\bibnamefont {Ribeiro-Palau}}, \bibinfo {author} {\bibfnamefont {K.}~\bibnamefont {Yang}}, \bibinfo {author} {\bibfnamefont {K.}~\bibnamefont {Watanabe}}, \bibinfo {author} {\bibfnamefont {T.}~\bibnamefont {Taniguchi}}, \bibinfo {author} {\bibfnamefont {J.}~\bibnamefont {Hone}}, \bibinfo {author} {\bibfnamefont {M.~O.}\ \bibnamefont {Goerbig}}, \ and\ \bibinfo {author} {\bibfnamefont {C.~R.}\ \bibnamefont {Dean}},\ }\href {\doibase 10.1103/PhysRevLett.122.026802} {\bibfield  {journal} {\bibinfo  {journal} {Physical Review Letters}\ }\textbf {\bibinfo {volume} {122}},\ \bibinfo {pages} {026802} (\bibinfo {year} {2019})}\BibitemShut {NoStop}%
\bibitem [{\citenamefont {Yang}\ \emph {et~al.}(2023)\citenamefont {Yang}, \citenamefont {Bai}, \citenamefont {Zibrov}, \citenamefont {Joy}, \citenamefont {Taniguchi}, \citenamefont {Watanabe}, \citenamefont {Skinner}, \citenamefont {Goerbig},\ and\ \citenamefont {Young}}]{Yang2023}%
  \BibitemOpen
  \bibfield  {author} {\bibinfo {author} {\bibfnamefont {F.}~\bibnamefont {Yang}}, \bibinfo {author} {\bibfnamefont {R.}~\bibnamefont {Bai}}, \bibinfo {author} {\bibfnamefont {A.~A.}\ \bibnamefont {Zibrov}}, \bibinfo {author} {\bibfnamefont {S.}~\bibnamefont {Joy}}, \bibinfo {author} {\bibfnamefont {T.}~\bibnamefont {Taniguchi}}, \bibinfo {author} {\bibfnamefont {K.}~\bibnamefont {Watanabe}}, \bibinfo {author} {\bibfnamefont {B.}~\bibnamefont {Skinner}}, \bibinfo {author} {\bibfnamefont {M.~O.}\ \bibnamefont {Goerbig}}, \ and\ \bibinfo {author} {\bibfnamefont {A.~F.}\ \bibnamefont {Young}},\ }\href {\doibase 10.1103/PhysRevLett.131.226501} {\bibfield  {journal} {\bibinfo  {journal} {Physical Review Letters}\ }\textbf {\bibinfo {volume} {131}},\ \bibinfo {pages} {226501} (\bibinfo {year} {2023})}\BibitemShut {NoStop}%
\bibitem [{\citenamefont {Seiler}\ \emph {et~al.}(2025)\citenamefont {Seiler}, \citenamefont {Statz}, \citenamefont {Eckel}, \citenamefont {Weimer}, \citenamefont {P{\ifmmode\ddot{o}\else\"{o}\fi}hls}, \citenamefont {Watanabe}, \citenamefont {Taniguchi}, \citenamefont {Zhang},\ and\ \citenamefont {Weitz}}]{Seiler2025}%
  \BibitemOpen
  \bibfield  {author} {\bibinfo {author} {\bibfnamefont {A.~M.}\ \bibnamefont {Seiler}}, \bibinfo {author} {\bibfnamefont {M.}~\bibnamefont {Statz}}, \bibinfo {author} {\bibfnamefont {C.}~\bibnamefont {Eckel}}, \bibinfo {author} {\bibfnamefont {I.}~\bibnamefont {Weimer}}, \bibinfo {author} {\bibfnamefont {J.}~\bibnamefont {P{\ifmmode\ddot{o}\else\"{o}\fi}hls}}, \bibinfo {author} {\bibfnamefont {K.}~\bibnamefont {Watanabe}}, \bibinfo {author} {\bibfnamefont {T.}~\bibnamefont {Taniguchi}}, \bibinfo {author} {\bibfnamefont {F.}~\bibnamefont {Zhang}}, \ and\ \bibinfo {author} {\bibfnamefont {R.~T.}\ \bibnamefont {Weitz}},\ }\href {\doibase 10.1038/s41467-025-64587-5} {\bibfield  {journal} {\bibinfo  {journal} {Nature Communications}\ }\textbf {\bibinfo {volume} {16}},\ \bibinfo {pages} {8921} (\bibinfo {year} {2025})}\BibitemShut {NoStop}%
\bibitem [{\citenamefont {Haug}\ \emph {et~al.}(2026)\citenamefont {Haug}, \citenamefont {Kumar}, \citenamefont {Firon}, \citenamefont {Yutushui}, \citenamefont {Watanabe}, \citenamefont {Taniguchi}, \citenamefont {Mross},\ and\ \citenamefont {Ronen}}]{Haug2026}%
  \BibitemOpen
  \bibfield  {author} {\bibinfo {author} {\bibfnamefont {A.}~\bibnamefont {Haug}}, \bibinfo {author} {\bibfnamefont {R.}~\bibnamefont {Kumar}}, \bibinfo {author} {\bibfnamefont {T.}~\bibnamefont {Firon}}, \bibinfo {author} {\bibfnamefont {M.}~\bibnamefont {Yutushui}}, \bibinfo {author} {\bibfnamefont {K.}~\bibnamefont {Watanabe}}, \bibinfo {author} {\bibfnamefont {T.}~\bibnamefont {Taniguchi}}, \bibinfo {author} {\bibfnamefont {D.~F.}\ \bibnamefont {Mross}}, \ and\ \bibinfo {author} {\bibfnamefont {Y.}~\bibnamefont {Ronen}},\ }\href {\doibase 10.1103/sh8l-v7yf} {\bibfield  {journal} {\bibinfo  {journal} {Physical Review X}\ }\textbf {\bibinfo {volume} {16}},\ \bibinfo {pages} {011039} (\bibinfo {year} {2026})}\BibitemShut {NoStop}%
\bibitem [{\citenamefont {Tsui}\ \emph {et~al.}(2024)\citenamefont {Tsui}, \citenamefont {He}, \citenamefont {Hu}, \citenamefont {Lake}, \citenamefont {Wang}, \citenamefont {Watanabe}, \citenamefont {Taniguchi}, \citenamefont {Zaletel},\ and\ \citenamefont {Yazdani}}]{Tsui2024}%
  \BibitemOpen
  \bibfield  {author} {\bibinfo {author} {\bibfnamefont {Y.-C.}\ \bibnamefont {Tsui}}, \bibinfo {author} {\bibfnamefont {M.}~\bibnamefont {He}}, \bibinfo {author} {\bibfnamefont {Y.}~\bibnamefont {Hu}}, \bibinfo {author} {\bibfnamefont {E.}~\bibnamefont {Lake}}, \bibinfo {author} {\bibfnamefont {T.}~\bibnamefont {Wang}}, \bibinfo {author} {\bibfnamefont {K.}~\bibnamefont {Watanabe}}, \bibinfo {author} {\bibfnamefont {T.}~\bibnamefont {Taniguchi}}, \bibinfo {author} {\bibfnamefont {M.~P.}\ \bibnamefont {Zaletel}}, \ and\ \bibinfo {author} {\bibfnamefont {A.}~\bibnamefont {Yazdani}},\ }\href {\doibase 10.1038/s41586-024-07212-7} {\bibfield  {journal} {\bibinfo  {journal} {Nature}\ }\textbf {\bibinfo {volume} {628}},\ \bibinfo {pages} {287} (\bibinfo {year} {2024})}\BibitemShut {NoStop}%
\bibitem [{\citenamefont {Sun}\ \emph {et~al.}(2026)\citenamefont {Sun}, \citenamefont {Deng}, \citenamefont {Xie}, \citenamefont {Ge}, \citenamefont {Li}, \citenamefont {Taniguchi}, \citenamefont {Watanabe},\ and\ \citenamefont {Liu}}]{Sun2026}%
  \BibitemOpen
  \bibfield  {author} {\bibinfo {author} {\bibfnamefont {Y.}~\bibnamefont {Sun}}, \bibinfo {author} {\bibfnamefont {J.}~\bibnamefont {Deng}}, \bibinfo {author} {\bibfnamefont {J.}~\bibnamefont {Xie}}, \bibinfo {author} {\bibfnamefont {D.}~\bibnamefont {Ge}}, \bibinfo {author} {\bibfnamefont {H.}~\bibnamefont {Li}}, \bibinfo {author} {\bibfnamefont {T.}~\bibnamefont {Taniguchi}}, \bibinfo {author} {\bibfnamefont {K.}~\bibnamefont {Watanabe}}, \ and\ \bibinfo {author} {\bibfnamefont {X.}~\bibnamefont {Liu}},\ }\href {\doibase 10.48550/arXiv.2609.12057} {\bibfield  {journal} {\bibinfo  {journal} {ArXiv e-prints}\ } (\bibinfo {year} {2026}),\ 10.48550/arXiv.2609.12057},\ \Eprint {http://arxiv.org/abs/2609.12057} {2609.12057} \BibitemShut {NoStop}%
\bibitem [{\citenamefont {Narasimhan}\ and\ \citenamefont {Ho}(1995)}]{Narasimhan1995}%
  \BibitemOpen
  \bibfield  {author} {\bibinfo {author} {\bibfnamefont {S.}~\bibnamefont {Narasimhan}}\ and\ \bibinfo {author} {\bibfnamefont {T.-L.}\ \bibnamefont {Ho}},\ }\href {\doibase 10.1103/PhysRevB.52.12291} {\bibfield  {journal} {\bibinfo  {journal} {Physical Review B}\ }\textbf {\bibinfo {volume} {52}},\ \bibinfo {pages} {12291} (\bibinfo {year} {1995})}\BibitemShut {NoStop}%
\bibitem [{\citenamefont {Zheng}\ and\ \citenamefont {Fertig}(1995)}]{Zheng1995}%
  \BibitemOpen
  \bibfield  {author} {\bibinfo {author} {\bibfnamefont {L.}~\bibnamefont {Zheng}}\ and\ \bibinfo {author} {\bibfnamefont {H.~A.}\ \bibnamefont {Fertig}},\ }\href {\doibase 10.1103/PhysRevB.52.12282} {\bibfield  {journal} {\bibinfo  {journal} {Physical Review B}\ }\textbf {\bibinfo {volume} {52}},\ \bibinfo {pages} {12282} (\bibinfo {year} {1995})}\BibitemShut {NoStop}%
\bibitem [{\citenamefont {Manoharan}\ \emph {et~al.}(1996)\citenamefont {Manoharan}, \citenamefont {Suen}, \citenamefont {Santos},\ and\ \citenamefont {Shayegan}}]{Manoharan1996}%
  \BibitemOpen
  \bibfield  {author} {\bibinfo {author} {\bibfnamefont {H.~C.}\ \bibnamefont {Manoharan}}, \bibinfo {author} {\bibfnamefont {Y.~W.}\ \bibnamefont {Suen}}, \bibinfo {author} {\bibfnamefont {M.~B.}\ \bibnamefont {Santos}}, \ and\ \bibinfo {author} {\bibfnamefont {M.}~\bibnamefont {Shayegan}},\ }\href {\doibase 10.1103/PhysRevLett.77.1813} {\bibfield  {journal} {\bibinfo  {journal} {Physical Review Letters}\ }\textbf {\bibinfo {volume} {77}},\ \bibinfo {pages} {1813} (\bibinfo {year} {1996})}\BibitemShut {NoStop}%
\bibitem [{\citenamefont {Zhou}\ \emph {et~al.}(2021)\citenamefont {Zhou}, \citenamefont {Sung}, \citenamefont {Brutschea}, \citenamefont {Esterlis}, \citenamefont {Wang}, \citenamefont {Scuri}, \citenamefont {Gelly}, \citenamefont {Heo}, \citenamefont {Taniguchi}, \citenamefont {Watanabe}, \citenamefont {Zar{\ifmmode\acute{a}\else\'{a}\fi}nd}, \citenamefont {Lukin}, \citenamefont {Kim}, \citenamefont {Demler},\ and\ \citenamefont {Park}}]{Zhou2021}%
  \BibitemOpen
  \bibfield  {author} {\bibinfo {author} {\bibfnamefont {Y.}~\bibnamefont {Zhou}}, \bibinfo {author} {\bibfnamefont {J.}~\bibnamefont {Sung}}, \bibinfo {author} {\bibfnamefont {E.}~\bibnamefont {Brutschea}}, \bibinfo {author} {\bibfnamefont {I.}~\bibnamefont {Esterlis}}, \bibinfo {author} {\bibfnamefont {Y.}~\bibnamefont {Wang}}, \bibinfo {author} {\bibfnamefont {G.}~\bibnamefont {Scuri}}, \bibinfo {author} {\bibfnamefont {R.~J.}\ \bibnamefont {Gelly}}, \bibinfo {author} {\bibfnamefont {H.}~\bibnamefont {Heo}}, \bibinfo {author} {\bibfnamefont {T.}~\bibnamefont {Taniguchi}}, \bibinfo {author} {\bibfnamefont {K.}~\bibnamefont {Watanabe}}, \bibinfo {author} {\bibfnamefont {G.}~\bibnamefont {Zar{\ifmmode\acute{a}\else\'{a}\fi}nd}}, \bibinfo {author} {\bibfnamefont {M.~D.}\ \bibnamefont {Lukin}}, \bibinfo {author} {\bibfnamefont {P.}~\bibnamefont {Kim}}, \bibinfo {author} {\bibfnamefont {E.}~\bibnamefont {Demler}}, \ and\ \bibinfo {author} {\bibfnamefont {H.}~\bibnamefont {Park}},\ }\href {\doibase
  10.1038/s41586-021-03560-w} {\bibfield  {journal} {\bibinfo  {journal} {Nature}\ }\textbf {\bibinfo {volume} {595}},\ \bibinfo {pages} {48} (\bibinfo {year} {2021})}\BibitemShut {NoStop}%
\bibitem [{\citenamefont {McCann}\ and\ \citenamefont {Fal{'}ko}(2006)}]{McCann2006}%
  \BibitemOpen
  \bibfield  {author} {\bibinfo {author} {\bibfnamefont {E.}~\bibnamefont {McCann}}\ and\ \bibinfo {author} {\bibfnamefont {V.~I.}\ \bibnamefont {Fal{'}ko}},\ }\href {\doibase 10.1103/PhysRevLett.96.086805} {\bibfield  {journal} {\bibinfo  {journal} {Physical Review Letters}\ }\textbf {\bibinfo {volume} {96}},\ \bibinfo {pages} {086805} (\bibinfo {year} {2006})}\BibitemShut {NoStop}%
\bibitem [{\citenamefont {C{\^o}t{\'e}}\ \emph {et~al.}(2010)\citenamefont {C{\^o}t{\'e}}, \citenamefont {Luo}, \citenamefont {Petrov}, \citenamefont {Barlas},\ and\ \citenamefont {MacDonald}}]{Cote2010}%
  \BibitemOpen
  \bibfield  {author} {\bibinfo {author} {\bibfnamefont {R.}~\bibnamefont {C{\^o}t{\'e}}}, \bibinfo {author} {\bibfnamefont {W.}~\bibnamefont {Luo}}, \bibinfo {author} {\bibfnamefont {B.}~\bibnamefont {Petrov}}, \bibinfo {author} {\bibfnamefont {Y.}~\bibnamefont {Barlas}}, \ and\ \bibinfo {author} {\bibfnamefont {A.~H.}\ \bibnamefont {MacDonald}},\ }\href {\doibase 10.1103/PhysRevB.82.245307} {\bibfield  {journal} {\bibinfo  {journal} {Phys. Rev. B}\ }\textbf {\bibinfo {volume} {82}},\ \bibinfo {pages} {245307} (\bibinfo {year} {2010})}\BibitemShut {NoStop}%
\bibitem [{\citenamefont {Sakurai}\ and\ \citenamefont {Yoshioka}(2012)}]{Sakurai2012}%
  \BibitemOpen
  \bibfield  {author} {\bibinfo {author} {\bibfnamefont {Y.}~\bibnamefont {Sakurai}}\ and\ \bibinfo {author} {\bibfnamefont {D.}~\bibnamefont {Yoshioka}},\ }\href {\doibase 10.1103/PhysRevB.85.045108} {\bibfield  {journal} {\bibinfo  {journal} {Physical Review B}\ }\textbf {\bibinfo {volume} {85}},\ \bibinfo {pages} {045108} (\bibinfo {year} {2012})}\BibitemShut {NoStop}%
\bibitem [{\citenamefont {Huang}\ \emph {et~al.}(2022)\citenamefont {Huang}, \citenamefont {Fu}, \citenamefont {Hickey}, \citenamefont {Alem}, \citenamefont {Lin}, \citenamefont {Watanabe}, \citenamefont {Taniguchi},\ and\ \citenamefont {Zhu}}]{Huang2022}%
  \BibitemOpen
  \bibfield  {author} {\bibinfo {author} {\bibfnamefont {K.}~\bibnamefont {Huang}}, \bibinfo {author} {\bibfnamefont {H.}~\bibnamefont {Fu}}, \bibinfo {author} {\bibfnamefont {D.~R.}\ \bibnamefont {Hickey}}, \bibinfo {author} {\bibfnamefont {N.}~\bibnamefont {Alem}}, \bibinfo {author} {\bibfnamefont {X.}~\bibnamefont {Lin}}, \bibinfo {author} {\bibfnamefont {K.}~\bibnamefont {Watanabe}}, \bibinfo {author} {\bibfnamefont {T.}~\bibnamefont {Taniguchi}}, \ and\ \bibinfo {author} {\bibfnamefont {J.}~\bibnamefont {Zhu}},\ }\href {\doibase 10.1103/PhysRevX.12.031019} {\bibfield  {journal} {\bibinfo  {journal} {Physical Review X}\ }\textbf {\bibinfo {volume} {12}},\ \bibinfo {pages} {031019} (\bibinfo {year} {2022})}\BibitemShut {NoStop}%
\bibitem [{\citenamefont {Kumar}\ \emph {et~al.}(2025)\citenamefont {Kumar}, \citenamefont {Haug}, \citenamefont {Kim}, \citenamefont {Yutushui}, \citenamefont {Khudiakov}, \citenamefont {Bhardwaj}, \citenamefont {Ilin}, \citenamefont {Watanabe}, \citenamefont {Taniguchi}, \citenamefont {Mross},\ and\ \citenamefont {Ronen}}]{Kumar2025}%
  \BibitemOpen
  \bibfield  {author} {\bibinfo {author} {\bibfnamefont {R.}~\bibnamefont {Kumar}}, \bibinfo {author} {\bibfnamefont {A.}~\bibnamefont {Haug}}, \bibinfo {author} {\bibfnamefont {J.}~\bibnamefont {Kim}}, \bibinfo {author} {\bibfnamefont {M.}~\bibnamefont {Yutushui}}, \bibinfo {author} {\bibfnamefont {K.}~\bibnamefont {Khudiakov}}, \bibinfo {author} {\bibfnamefont {V.}~\bibnamefont {Bhardwaj}}, \bibinfo {author} {\bibfnamefont {A.}~\bibnamefont {Ilin}}, \bibinfo {author} {\bibfnamefont {K.}~\bibnamefont {Watanabe}}, \bibinfo {author} {\bibfnamefont {T.}~\bibnamefont {Taniguchi}}, \bibinfo {author} {\bibfnamefont {D.~F.}\ \bibnamefont {Mross}}, \ and\ \bibinfo {author} {\bibfnamefont {Y.}~\bibnamefont {Ronen}},\ }\href {\doibase 10.1038/s41467-025-62650-9} {\bibfield  {journal} {\bibinfo  {journal} {Nature Communications}\ }\textbf {\bibinfo {volume} {16}},\ \bibinfo {pages} {7255} (\bibinfo {year} {2025})}\BibitemShut {NoStop}%
\bibitem [{\citenamefont {Barlas}\ \emph {et~al.}(2008)\citenamefont {Barlas}, \citenamefont {C{\ifmmode\hat{o}\else\^{o}\fi}t{\ifmmode\acute{e}\else\'{e}\fi}}, \citenamefont {Nomura},\ and\ \citenamefont {MacDonald}}]{Barlas2008}%
  \BibitemOpen
  \bibfield  {author} {\bibinfo {author} {\bibfnamefont {Y.}~\bibnamefont {Barlas}}, \bibinfo {author} {\bibfnamefont {R.}~\bibnamefont {C{\ifmmode\hat{o}\else\^{o}\fi}t{\ifmmode\acute{e}\else\'{e}\fi}}}, \bibinfo {author} {\bibfnamefont {K.}~\bibnamefont {Nomura}}, \ and\ \bibinfo {author} {\bibfnamefont {A.~H.}\ \bibnamefont {MacDonald}},\ }\href {\doibase 10.1103/PhysRevLett.101.097601} {\bibfield  {journal} {\bibinfo  {journal} {Physical Review Letters}\ }\textbf {\bibinfo {volume} {101}},\ \bibinfo {pages} {097601} (\bibinfo {year} {2008})}\BibitemShut {NoStop}%
\bibitem [{\citenamefont {Zhao}\ \emph {et~al.}(2010)\citenamefont {Zhao}, \citenamefont {Cadden-Zimansky}, \citenamefont {Jiang},\ and\ \citenamefont {Kim}}]{Zhao2010}%
  \BibitemOpen
  \bibfield  {author} {\bibinfo {author} {\bibfnamefont {Y.}~\bibnamefont {Zhao}}, \bibinfo {author} {\bibfnamefont {P.}~\bibnamefont {Cadden-Zimansky}}, \bibinfo {author} {\bibfnamefont {Z.}~\bibnamefont {Jiang}}, \ and\ \bibinfo {author} {\bibfnamefont {P.}~\bibnamefont {Kim}},\ }\href {\doibase 10.1103/PhysRevLett.104.066801} {\bibfield  {journal} {\bibinfo  {journal} {Physical Review Letters}\ }\textbf {\bibinfo {volume} {104}},\ \bibinfo {pages} {066801} (\bibinfo {year} {2010})}\BibitemShut {NoStop}%
\bibitem [{\citenamefont {Feldman}\ \emph {et~al.}(2009)\citenamefont {Feldman}, \citenamefont {Martin},\ and\ \citenamefont {Yacoby}}]{Feldman2009}%
  \BibitemOpen
  \bibfield  {author} {\bibinfo {author} {\bibfnamefont {B.~E.}\ \bibnamefont {Feldman}}, \bibinfo {author} {\bibfnamefont {J.}~\bibnamefont {Martin}}, \ and\ \bibinfo {author} {\bibfnamefont {A.}~\bibnamefont {Yacoby}},\ }\href {\doibase 10.1038/nphys1406} {\bibfield  {journal} {\bibinfo  {journal} {Nature Physics}\ }\textbf {\bibinfo {volume} {5}},\ \bibinfo {pages} {889} (\bibinfo {year} {2009})}\BibitemShut {NoStop}%
\bibitem [{\citenamefont {Weitz}\ \emph {et~al.}(2010)\citenamefont {Weitz}, \citenamefont {Allen}, \citenamefont {Feldman}, \citenamefont {Martin},\ and\ \citenamefont {Yacoby}}]{Weitz2010}%
  \BibitemOpen
  \bibfield  {author} {\bibinfo {author} {\bibfnamefont {R.~T.}\ \bibnamefont {Weitz}}, \bibinfo {author} {\bibfnamefont {M.~T.}\ \bibnamefont {Allen}}, \bibinfo {author} {\bibfnamefont {B.~E.}\ \bibnamefont {Feldman}}, \bibinfo {author} {\bibfnamefont {J.}~\bibnamefont {Martin}}, \ and\ \bibinfo {author} {\bibfnamefont {A.}~\bibnamefont {Yacoby}},\ }\href {\doibase 10.1126/science.1194988} {\bibfield  {journal} {\bibinfo  {journal} {Science}\ }\textbf {\bibinfo {volume} {330}},\ \bibinfo {pages} {812} (\bibinfo {year} {2010})}\BibitemShut {NoStop}%
\bibitem [{\citenamefont {Hunt}\ \emph {et~al.}(2017)\citenamefont {Hunt}, \citenamefont {Li}, \citenamefont {Zibrov}, \citenamefont {Wang}, \citenamefont {Taniguchi}, \citenamefont {Watanabe}, \citenamefont {Hone}, \citenamefont {Dean}, \citenamefont {Zaletel}, \citenamefont {Ashoori},\ and\ \citenamefont {Young}}]{Hunt2017}%
  \BibitemOpen
  \bibfield  {author} {\bibinfo {author} {\bibfnamefont {B.~M.}\ \bibnamefont {Hunt}}, \bibinfo {author} {\bibfnamefont {J.~I.~A.}\ \bibnamefont {Li}}, \bibinfo {author} {\bibfnamefont {A.~A.}\ \bibnamefont {Zibrov}}, \bibinfo {author} {\bibfnamefont {L.}~\bibnamefont {Wang}}, \bibinfo {author} {\bibfnamefont {T.}~\bibnamefont {Taniguchi}}, \bibinfo {author} {\bibfnamefont {K.}~\bibnamefont {Watanabe}}, \bibinfo {author} {\bibfnamefont {J.}~\bibnamefont {Hone}}, \bibinfo {author} {\bibfnamefont {C.~R.}\ \bibnamefont {Dean}}, \bibinfo {author} {\bibfnamefont {M.}~\bibnamefont {Zaletel}}, \bibinfo {author} {\bibfnamefont {R.~C.}\ \bibnamefont {Ashoori}}, \ and\ \bibinfo {author} {\bibfnamefont {A.~F.}\ \bibnamefont {Young}},\ }\href {\doibase 10.1038/s41467-017-00824-w} {\bibfield  {journal} {\bibinfo  {journal} {Nature Communications}\ }\textbf {\bibinfo {volume} {8}},\ \bibinfo {pages} {948} (\bibinfo {year} {2017})}\BibitemShut {NoStop}%
\bibitem [{\citenamefont {Zibrov}\ \emph {et~al.}(2017)\citenamefont {Zibrov}, \citenamefont {Kometter}, \citenamefont {Zhou}, \citenamefont {Spanton}, \citenamefont {Taniguchi}, \citenamefont {Watanabe}, \citenamefont {Zaletel},\ and\ \citenamefont {Young}}]{Zibrov2017}%
  \BibitemOpen
  \bibfield  {author} {\bibinfo {author} {\bibfnamefont {A.~A.}\ \bibnamefont {Zibrov}}, \bibinfo {author} {\bibfnamefont {C.}~\bibnamefont {Kometter}}, \bibinfo {author} {\bibfnamefont {H.}~\bibnamefont {Zhou}}, \bibinfo {author} {\bibfnamefont {E.~M.}\ \bibnamefont {Spanton}}, \bibinfo {author} {\bibfnamefont {T.}~\bibnamefont {Taniguchi}}, \bibinfo {author} {\bibfnamefont {K.}~\bibnamefont {Watanabe}}, \bibinfo {author} {\bibfnamefont {M.~P.}\ \bibnamefont {Zaletel}}, \ and\ \bibinfo {author} {\bibfnamefont {A.~F.}\ \bibnamefont {Young}},\ }\href {\doibase 10.1038/nature23893} {\bibfield  {journal} {\bibinfo  {journal} {Nature}\ }\textbf {\bibinfo {volume} {549}},\ \bibinfo {pages} {360} (\bibinfo {year} {2017})}\BibitemShut {NoStop}%
\bibitem [{\citenamefont {Li}\ \emph {et~al.}(2017)\citenamefont {Li}, \citenamefont {Tan}, \citenamefont {Chen}, \citenamefont {Zeng}, \citenamefont {Taniguchi}, \citenamefont {Watanabe}, \citenamefont {Hone},\ and\ \citenamefont {Dean}}]{Li2017}%
  \BibitemOpen
  \bibfield  {author} {\bibinfo {author} {\bibfnamefont {J.~I.~A.}\ \bibnamefont {Li}}, \bibinfo {author} {\bibfnamefont {C.}~\bibnamefont {Tan}}, \bibinfo {author} {\bibfnamefont {S.}~\bibnamefont {Chen}}, \bibinfo {author} {\bibfnamefont {Y.}~\bibnamefont {Zeng}}, \bibinfo {author} {\bibfnamefont {T.}~\bibnamefont {Taniguchi}}, \bibinfo {author} {\bibfnamefont {K.}~\bibnamefont {Watanabe}}, \bibinfo {author} {\bibfnamefont {J.}~\bibnamefont {Hone}}, \ and\ \bibinfo {author} {\bibfnamefont {C.~R.}\ \bibnamefont {Dean}},\ }\href {\doibase 10.1126/science.aao2521} {\bibfield  {journal} {\bibinfo  {journal} {Science (New York, N.Y.)}\ }\textbf {\bibinfo {volume} {358}},\ \bibinfo {pages} {648} (\bibinfo {year} {2017})}\BibitemShut {NoStop}%
\bibitem [{\citenamefont {Wang}\ \emph {et~al.}(2013)\citenamefont {Wang}, \citenamefont {Meric}, \citenamefont {Huang}, \citenamefont {Gao}, \citenamefont {Gao}, \citenamefont {Tran}, \citenamefont {Taniguchi}, \citenamefont {Watanabe}, \citenamefont {Campos}, \citenamefont {Muller}, \citenamefont {Guo}, \citenamefont {Kim}, \citenamefont {Hone}, \citenamefont {Shepard},\ and\ \citenamefont {Dean}}]{Wang2013}%
  \BibitemOpen
  \bibfield  {author} {\bibinfo {author} {\bibfnamefont {L.}~\bibnamefont {Wang}}, \bibinfo {author} {\bibfnamefont {I.}~\bibnamefont {Meric}}, \bibinfo {author} {\bibfnamefont {P.~Y.}\ \bibnamefont {Huang}}, \bibinfo {author} {\bibfnamefont {Q.}~\bibnamefont {Gao}}, \bibinfo {author} {\bibfnamefont {Y.}~\bibnamefont {Gao}}, \bibinfo {author} {\bibfnamefont {H.}~\bibnamefont {Tran}}, \bibinfo {author} {\bibfnamefont {T.}~\bibnamefont {Taniguchi}}, \bibinfo {author} {\bibfnamefont {K.}~\bibnamefont {Watanabe}}, \bibinfo {author} {\bibfnamefont {L.~M.}\ \bibnamefont {Campos}}, \bibinfo {author} {\bibfnamefont {D.~A.}\ \bibnamefont {Muller}}, \bibinfo {author} {\bibfnamefont {J.}~\bibnamefont {Guo}}, \bibinfo {author} {\bibfnamefont {P.}~\bibnamefont {Kim}}, \bibinfo {author} {\bibfnamefont {J.}~\bibnamefont {Hone}}, \bibinfo {author} {\bibfnamefont {K.~L.}\ \bibnamefont {Shepard}}, \ and\ \bibinfo {author} {\bibfnamefont {C.~R.}\ \bibnamefont {Dean}},\ }\href {\doibase 10.1126/science.1244358} {\bibfield
  {journal} {\bibinfo  {journal} {Science}\ }\textbf {\bibinfo {volume} {342}},\ \bibinfo {pages} {614} (\bibinfo {year} {2013})}\BibitemShut {NoStop}%
\bibitem [{\citenamefont {Huang}\ \emph {et~al.}(2025)\citenamefont {Huang}, \citenamefont {Balram}, \citenamefont {Fu}, \citenamefont {Guo}, \citenamefont {Watanabe}, \citenamefont {Taniguchi}, \citenamefont {Jain},\ and\ \citenamefont {Zhu}}]{Huang2025}%
  \BibitemOpen
  \bibfield  {author} {\bibinfo {author} {\bibfnamefont {K.}~\bibnamefont {Huang}}, \bibinfo {author} {\bibfnamefont {A.}~\bibnamefont {Balram}}, \bibinfo {author} {\bibfnamefont {H.}~\bibnamefont {Fu}}, \bibinfo {author} {\bibfnamefont {C.}~\bibnamefont {Guo}}, \bibinfo {author} {\bibfnamefont {K.}~\bibnamefont {Watanabe}}, \bibinfo {author} {\bibfnamefont {T.}~\bibnamefont {Taniguchi}}, \bibinfo {author} {\bibfnamefont {J.}~\bibnamefont {Jain}}, \ and\ \bibinfo {author} {\bibfnamefont {J.}~\bibnamefont {Zhu}},\ }\href {\doibase 10.1103/kfn2-qggs} {\bibfield  {journal} {\bibinfo  {journal} {Physical Review X}\ }\textbf {\bibinfo {volume} {15}},\ \bibinfo {pages} {031023} (\bibinfo {year} {2025})}\BibitemShut {NoStop}%
\bibitem [{\citenamefont {Xia}\ \emph {et~al.}(2004)\citenamefont {Xia}, \citenamefont {Pan}, \citenamefont {Vicente}, \citenamefont {Adams}, \citenamefont {Sullivan}, \citenamefont {Stormer}, \citenamefont {Tsui}, \citenamefont {Pfeiffer}, \citenamefont {Baldwin},\ and\ \citenamefont {West}}]{Xia2004}%
  \BibitemOpen
  \bibfield  {author} {\bibinfo {author} {\bibfnamefont {J.~S.}\ \bibnamefont {Xia}}, \bibinfo {author} {\bibfnamefont {W.}~\bibnamefont {Pan}}, \bibinfo {author} {\bibfnamefont {C.~L.}\ \bibnamefont {Vicente}}, \bibinfo {author} {\bibfnamefont {E.~D.}\ \bibnamefont {Adams}}, \bibinfo {author} {\bibfnamefont {N.~S.}\ \bibnamefont {Sullivan}}, \bibinfo {author} {\bibfnamefont {H.~L.}\ \bibnamefont {Stormer}}, \bibinfo {author} {\bibfnamefont {D.~C.}\ \bibnamefont {Tsui}}, \bibinfo {author} {\bibfnamefont {L.~N.}\ \bibnamefont {Pfeiffer}}, \bibinfo {author} {\bibfnamefont {K.~W.}\ \bibnamefont {Baldwin}}, \ and\ \bibinfo {author} {\bibfnamefont {K.~W.}\ \bibnamefont {West}},\ }\href {\doibase 10.1103/PhysRevLett.93.176809} {\bibfield  {journal} {\bibinfo  {journal} {Physical Review Letters}\ }\textbf {\bibinfo {volume} {93}},\ \bibinfo {pages} {176809} (\bibinfo {year} {2004})}\BibitemShut {NoStop}%
\bibitem [{\citenamefont {Monarkha}\ and\ \citenamefont {Syvokon}(2012)}]{Monarkha2012}%
  \BibitemOpen
  \bibfield  {author} {\bibinfo {author} {\bibfnamefont {Y.~P.}\ \bibnamefont {Monarkha}}\ and\ \bibinfo {author} {\bibfnamefont {V.~E.}\ \bibnamefont {Syvokon}},\ }\href {\doibase 10.1063/1.4770504} {\bibfield  {journal} {\bibinfo  {journal} {Low Temperature Physics}\ }\textbf {\bibinfo {volume} {38}},\ \bibinfo {pages} {1067} (\bibinfo {year} {2012})}\BibitemShut {NoStop}%
\bibitem [{\citenamefont {Domaretskiy}\ \emph {et~al.}(2026)\citenamefont {Domaretskiy}, \citenamefont {Hayward}, \citenamefont {Nguyen}, \citenamefont {Benaglia}, \citenamefont {Indykiewicz}, \citenamefont {Vignaud}, \citenamefont {Zhang}, \citenamefont {Watanabe}, \citenamefont {Taniguchi}, \citenamefont {Fal'ko}, \citenamefont {Fumagalli}, \citenamefont {Ponomarenko}, \citenamefont {Grigorieva},\ and\ \citenamefont {Geim}}]{Domaretskiy2026}%
  \BibitemOpen
  \bibfield  {author} {\bibinfo {author} {\bibfnamefont {D.}~\bibnamefont {Domaretskiy}}, \bibinfo {author} {\bibfnamefont {N.}~\bibnamefont {Hayward}}, \bibinfo {author} {\bibfnamefont {V.~H.}\ \bibnamefont {Nguyen}}, \bibinfo {author} {\bibfnamefont {S.}~\bibnamefont {Benaglia}}, \bibinfo {author} {\bibfnamefont {K.}~\bibnamefont {Indykiewicz}}, \bibinfo {author} {\bibfnamefont {H.}~\bibnamefont {Vignaud}}, \bibinfo {author} {\bibfnamefont {J.}~\bibnamefont {Zhang}}, \bibinfo {author} {\bibfnamefont {K.}~\bibnamefont {Watanabe}}, \bibinfo {author} {\bibfnamefont {T.}~\bibnamefont {Taniguchi}}, \bibinfo {author} {\bibfnamefont {V.~I.}\ \bibnamefont {Fal'ko}}, \bibinfo {author} {\bibfnamefont {L.}~\bibnamefont {Fumagalli}}, \bibinfo {author} {\bibfnamefont {L.~A.}\ \bibnamefont {Ponomarenko}}, \bibinfo {author} {\bibfnamefont {I.~V.}\ \bibnamefont {Grigorieva}}, \ and\ \bibinfo {author} {\bibfnamefont {A.~K.}\ \bibnamefont {Geim}},\ }\href {http://arxiv.org/abs/2603.29891} {\bibfield  {journal} {\bibinfo
  {journal} {arXiv:2603.29891}\ } (\bibinfo {year} {2026})}\BibitemShut {NoStop}%
\bibitem [{\citenamefont {Deng}\ \emph {et~al.}(2012)\citenamefont {Deng}, \citenamefont {Kumar}, \citenamefont {Manfra}, \citenamefont {Pfeiffer}, \citenamefont {West},\ and\ \citenamefont {Csáthy}}]{Deng2012}%
  \BibitemOpen
  \bibfield  {author} {\bibinfo {author} {\bibfnamefont {N.}~\bibnamefont {Deng}}, \bibinfo {author} {\bibfnamefont {A.}~\bibnamefont {Kumar}}, \bibinfo {author} {\bibfnamefont {M.~J.}\ \bibnamefont {Manfra}}, \bibinfo {author} {\bibfnamefont {L.~N.}\ \bibnamefont {Pfeiffer}}, \bibinfo {author} {\bibfnamefont {K.~W.}\ \bibnamefont {West}}, \ and\ \bibinfo {author} {\bibfnamefont {G.~A.}\ \bibnamefont {Csáthy}},\ }\href {\doibase 10.1103/PhysRevLett.108.086803} {\bibfield  {journal} {\bibinfo  {journal} {Physical Review Letters}\ }\textbf {\bibinfo {volume} {108}},\ \bibinfo {pages} {086803} (\bibinfo {year} {2012})}\BibitemShut {NoStop}%
\bibitem [{\citenamefont {Dora}\ and\ \citenamefont {Balram}(2023)}]{Dora2023}%
  \BibitemOpen
  \bibfield  {author} {\bibinfo {author} {\bibfnamefont {R.~K.}\ \bibnamefont {Dora}}\ and\ \bibinfo {author} {\bibfnamefont {A.~C.}\ \bibnamefont {Balram}},\ }\href {\doibase 10.1103/PhysRevB.108.235153} {\bibfield  {journal} {\bibinfo  {journal} {Physical Review B}\ }\textbf {\bibinfo {volume} {108}},\ \bibinfo {pages} {235153} (\bibinfo {year} {2023})}\BibitemShut {NoStop}%
\bibitem [{\citenamefont {Hatke}\ \emph {et~al.}(2014)\citenamefont {Hatke}, \citenamefont {Liu}, \citenamefont {Magill}, \citenamefont {Moon}, \citenamefont {Engel}, \citenamefont {Shayegan}, \citenamefont {Pfeiffer}, \citenamefont {West},\ and\ \citenamefont {Baldwin}}]{Hatke2014}%
  \BibitemOpen
  \bibfield  {author} {\bibinfo {author} {\bibfnamefont {A.~T.}\ \bibnamefont {Hatke}}, \bibinfo {author} {\bibfnamefont {Y.}~\bibnamefont {Liu}}, \bibinfo {author} {\bibfnamefont {B.~A.}\ \bibnamefont {Magill}}, \bibinfo {author} {\bibfnamefont {B.~H.}\ \bibnamefont {Moon}}, \bibinfo {author} {\bibfnamefont {L.~W.}\ \bibnamefont {Engel}}, \bibinfo {author} {\bibfnamefont {M.}~\bibnamefont {Shayegan}}, \bibinfo {author} {\bibfnamefont {L.~N.}\ \bibnamefont {Pfeiffer}}, \bibinfo {author} {\bibfnamefont {K.~W.}\ \bibnamefont {West}}, \ and\ \bibinfo {author} {\bibfnamefont {K.~W.}\ \bibnamefont {Baldwin}},\ }\href {\doibase 10.1038/ncomms5154} {\bibfield  {journal} {\bibinfo  {journal} {Nature Communications}\ }\textbf {\bibinfo {volume} {5}},\ \bibinfo {pages} {4154} (\bibinfo {year} {2014})}\BibitemShut {NoStop}%
\bibitem [{\citenamefont {Lewis}\ \emph {et~al.}(2005)\citenamefont {Lewis}, \citenamefont {Chen}, \citenamefont {Engel}, \citenamefont {Tsui}, \citenamefont {Pfeiffer},\ and\ \citenamefont {West}}]{Lewis2005}%
  \BibitemOpen
  \bibfield  {author} {\bibinfo {author} {\bibfnamefont {R.~M.}\ \bibnamefont {Lewis}}, \bibinfo {author} {\bibfnamefont {Y.~P.}\ \bibnamefont {Chen}}, \bibinfo {author} {\bibfnamefont {L.~W.}\ \bibnamefont {Engel}}, \bibinfo {author} {\bibfnamefont {D.~C.}\ \bibnamefont {Tsui}}, \bibinfo {author} {\bibfnamefont {L.~N.}\ \bibnamefont {Pfeiffer}}, \ and\ \bibinfo {author} {\bibfnamefont {K.~W.}\ \bibnamefont {West}},\ }\href {\doibase 10.1103/PhysRevB.71.081301} {\bibfield  {journal} {\bibinfo  {journal} {Physical Review B}\ }\textbf {\bibinfo {volume} {71}},\ \bibinfo {pages} {081301} (\bibinfo {year} {2005})}\BibitemShut {NoStop}%
\bibitem [{\citenamefont {Wang}\ \emph {et~al.}(2015)\citenamefont {Wang}, \citenamefont {Fu}, \citenamefont {Du}, \citenamefont {Liu}, \citenamefont {Wang}, \citenamefont {Pfeiffer}, \citenamefont {West}, \citenamefont {Du},\ and\ \citenamefont {Lin}}]{Wang2015}%
  \BibitemOpen
  \bibfield  {author} {\bibinfo {author} {\bibfnamefont {X.}~\bibnamefont {Wang}}, \bibinfo {author} {\bibfnamefont {H.}~\bibnamefont {Fu}}, \bibinfo {author} {\bibfnamefont {L.}~\bibnamefont {Du}}, \bibinfo {author} {\bibfnamefont {X.}~\bibnamefont {Liu}}, \bibinfo {author} {\bibfnamefont {P.}~\bibnamefont {Wang}}, \bibinfo {author} {\bibfnamefont {L.~N.}\ \bibnamefont {Pfeiffer}}, \bibinfo {author} {\bibfnamefont {K.~W.}\ \bibnamefont {West}}, \bibinfo {author} {\bibfnamefont {R.-R.}\ \bibnamefont {Du}}, \ and\ \bibinfo {author} {\bibfnamefont {X.}~\bibnamefont {Lin}},\ }\href {\doibase 10.1103/PhysRevB.91.115301} {\bibfield  {journal} {\bibinfo  {journal} {Physical Review B}\ }\textbf {\bibinfo {volume} {91}},\ \bibinfo {pages} {115301} (\bibinfo {year} {2015})}\BibitemShut {NoStop}%
\bibitem [{\citenamefont {Le~Breton}\ \emph {et~al.}(2022)\citenamefont {Le~Breton}, \citenamefont {Delagrange}, \citenamefont {Hong}, \citenamefont {Garg}, \citenamefont {Watanabe}, \citenamefont {Taniguchi}, \citenamefont {Ribeiro-Palau}, \citenamefont {Roulleau}, \citenamefont {Roche},\ and\ \citenamefont {Parmentier}}]{LeBreton2022}%
  \BibitemOpen
  \bibfield  {author} {\bibinfo {author} {\bibfnamefont {G.}~\bibnamefont {Le~Breton}}, \bibinfo {author} {\bibfnamefont {R.}~\bibnamefont {Delagrange}}, \bibinfo {author} {\bibfnamefont {Y.}~\bibnamefont {Hong}}, \bibinfo {author} {\bibfnamefont {M.}~\bibnamefont {Garg}}, \bibinfo {author} {\bibfnamefont {K.}~\bibnamefont {Watanabe}}, \bibinfo {author} {\bibfnamefont {T.}~\bibnamefont {Taniguchi}}, \bibinfo {author} {\bibfnamefont {R.}~\bibnamefont {Ribeiro-Palau}}, \bibinfo {author} {\bibfnamefont {P.}~\bibnamefont {Roulleau}}, \bibinfo {author} {\bibfnamefont {P.}~\bibnamefont {Roche}}, \ and\ \bibinfo {author} {\bibfnamefont {F.~D.}\ \bibnamefont {Parmentier}},\ }\href {\doibase 10.1103/PhysRevLett.129.116803} {\bibfield  {journal} {\bibinfo  {journal} {Physical Review Letters}\ }\textbf {\bibinfo {volume} {129}},\ \bibinfo {pages} {116803} (\bibinfo {year} {2022})}\BibitemShut {NoStop}%
\bibitem [{\citenamefont {Levin}\ and\ \citenamefont {Halperin}(2009)}]{Levin2009}%
  \BibitemOpen
  \bibfield  {author} {\bibinfo {author} {\bibfnamefont {M.}~\bibnamefont {Levin}}\ and\ \bibinfo {author} {\bibfnamefont {B.~I.}\ \bibnamefont {Halperin}},\ }\href {\doibase 10.1103/PhysRevB.79.205301} {\bibfield  {journal} {\bibinfo  {journal} {Physical Review B}\ }\textbf {\bibinfo {volume} {79}},\ \bibinfo {pages} {205301} (\bibinfo {year} {2009})}\BibitemShut {NoStop}%
\bibitem [{\citenamefont {Polshyn}\ \emph {et~al.}(2018)\citenamefont {Polshyn}, \citenamefont {Zhou}, \citenamefont {Spanton}, \citenamefont {Taniguchi}, \citenamefont {Watanabe},\ and\ \citenamefont {Young}}]{Polshyn2018}%
  \BibitemOpen
  \bibfield  {author} {\bibinfo {author} {\bibfnamefont {H.}~\bibnamefont {Polshyn}}, \bibinfo {author} {\bibfnamefont {H.}~\bibnamefont {Zhou}}, \bibinfo {author} {\bibfnamefont {E.~M.}\ \bibnamefont {Spanton}}, \bibinfo {author} {\bibfnamefont {T.}~\bibnamefont {Taniguchi}}, \bibinfo {author} {\bibfnamefont {K.}~\bibnamefont {Watanabe}}, \ and\ \bibinfo {author} {\bibfnamefont {A.~F.}\ \bibnamefont {Young}},\ }\href {\doibase 10.1103/PhysRevLett.121.226801} {\bibfield  {journal} {\bibinfo  {journal} {Physical Review Letters}\ }\textbf {\bibinfo {volume} {121}},\ \bibinfo {pages} {226801} (\bibinfo {year} {2018})}\BibitemShut {NoStop}%
\bibitem [{\citenamefont {Zeng}\ \emph {et~al.}(2019)\citenamefont {Zeng}, \citenamefont {Li}, \citenamefont {Dietrich}, \citenamefont {Ghosh}, \citenamefont {Watanabe}, \citenamefont {Taniguchi}, \citenamefont {Hone},\ and\ \citenamefont {Dean}}]{Zeng2019}%
  \BibitemOpen
  \bibfield  {author} {\bibinfo {author} {\bibfnamefont {Y.}~\bibnamefont {Zeng}}, \bibinfo {author} {\bibfnamefont {J.~I.~A.}\ \bibnamefont {Li}}, \bibinfo {author} {\bibfnamefont {S.~A.}\ \bibnamefont {Dietrich}}, \bibinfo {author} {\bibfnamefont {O.~M.}\ \bibnamefont {Ghosh}}, \bibinfo {author} {\bibfnamefont {K.}~\bibnamefont {Watanabe}}, \bibinfo {author} {\bibfnamefont {T.}~\bibnamefont {Taniguchi}}, \bibinfo {author} {\bibfnamefont {J.}~\bibnamefont {Hone}}, \ and\ \bibinfo {author} {\bibfnamefont {C.~R.}\ \bibnamefont {Dean}},\ }\href {\doibase 10.1103/PhysRevLett.122.137701} {\bibfield  {journal} {\bibinfo  {journal} {Physical Review Letters}\ }\textbf {\bibinfo {volume} {122}},\ \bibinfo {pages} {137701} (\bibinfo {year} {2019})},\ \Eprint {http://arxiv.org/abs/1805.04904} {arXiv:1805.04904} \BibitemShut {NoStop}%
\end{thebibliography}%

\end{document}